\documentclass[aps,prb,reprint,superscriptaddress,nofootinbib]{revtex4-2}
\usepackage{amsmath}
\usepackage{amssymb}
\usepackage{bm}
\usepackage{graphicx}
\usepackage{xcolor}
\usepackage{placeins}
\usepackage[T1,T2A]{fontenc}
\usepackage[utf8]{inputenc}

\DeclareUnicodeCharacter{2082}{\ensuremath{{}_2}}
\usepackage[russian,english]{babel}
\usepackage{csquotes}
\usepackage[normalem]{ulem}
\usepackage{mathrsfs}
\usepackage[scr=esstix,cal=boondox]{mathalfa}
\usepackage[colorlinks=true,citecolor=green!60!black,linkcolor=blue,urlcolor=blue]{hyperref}
\usepackage{orcidlink}

\def\dfrac{\displaystyle\frac}

\newcommand{\bk}{\bm k}

\newcommand{\bq}{\bm q}
\newcommand{\bp}{\bm p}

\begin{document}

\title{Luminescence of Two-Dimensional Suris Tetrons: A Microscopic Approach}
\author{M. M. Glazov\orcidlink{0000-0003-4462-0749}}\email{glazov@coherent.ioffe.ru}
\affiliation{Ioffe Institute, 194021 St. Petersburg, Russia}
\author{M. A. Semina\orcidlink{0000-0003-3796-2329}}
\affiliation{Ioffe Institute, 194021 St. Petersburg, Russia}
\date{\today}
\begin{abstract}
The luminescence of a two-dimensional electron system in the trion spectral region is studied within a microscopic model of the Suris tetron. Two main radiative recombination channels are considered: direct recombination of the exciton component of the tetron and recombination with recoil, which leaves an electron--hole excitation in the Fermi sea. Expressions for the luminescence spectrum are obtained taking into account the polaron dispersion, the restrictions imposed by the Pauli principle, and the energy dependence of the electron--exciton scattering matrix. In addition to the main peak, whose low-energy wing is broadened by the energy distribution of the tetrons, a high-energy feature appears in the spectrum. Its position is determined by the boundaries of the kinematically allowed region of transitions, while its intensity is substantially enhanced as this region approaches the pole of the scattering matrix near the endpoint of the polaron branch. The luminescence spectrum cannot be reduced to the absorption spectral function and contains additional information about the correlation of the trion with a hole in the Fermi sea.


\textit{\textbf{This paper has been prepared for the special issue of \href{https://journals.ioffe.ru/journals/12}{Semiconductors} journal devoted to 90th anniversary of R.A. Suris.}}
\end{abstract}
\maketitle

\section{Introduction}
At the dawn of the new millennium, R. A. Suris published two papers~\cite{surisExcitonsTrionsModified2001,ossauOpticalProperties2D2003} on the optical spectra of doped quantum wells (Ref.~\cite{ossauOpticalProperties2D2003} is available online as~\cite{surisCorrelationTrionHole2013}). By then, lines associated with the excitation and emission of three-particle complexes, $X^-$ and $X^+$ trions (charged excitons), had already been observed in the spectra of quasi-two-dimensional heterostructures based on II--VI and III--V semiconductors~\cite{khengObservationNegativelyCharged1993,finkelsteinOpticalSpectroscopyTwoDimensional1995}. Subsequent studies revealed such striking effects as the redistribution of oscillator strength between the exciton and trion as the resident electron density varies~\cite{astakhovOscillatorStrengthTrion2000} (see the review~\cite{seminaLocalizedExcitonsTrions2022}). At that time, there was no microscopic understanding of resonant light absorption accompanied by trion formation. In the qualitative picture, excitation of a \enquote{virtual} exciton leads to trion formation when a resident electron is present near the exciton. This approach was useful for describing several effects, including spin orientation of resident electrons~\cite{ivchenko237}, but had clear limitations. In particular, it did not adequately account for the Fermi sea and many-body effects.
Suris's papers~\cite{surisExcitonsTrionsModified2001,ossauOpticalProperties2D2003} presented a microscopic theory of trion photoexcitation that predicted a correlation between the photoexcited three-particle complex and a hole in the Fermi sea of resident electrons (see also Ref.~\cite{rapaportNegativelyChargedPolaritons2001}). The resulting correlated state was later called a \enquote{Suris tetron}~\cite{koudinovSurisTetronsPossible2014}. Reference~\cite{koudinovSurisTetronsPossible2014} reported the possible experimental observation of Suris tetrons in the photoluminescence spectra of doped quantum wells. These papers~\cite{surisExcitonsTrionsModified2001,ossauOpticalProperties2D2003} were well ahead of their time because the effects of Coulomb interaction and carrier localization were comparable in the conventional semiconductor heterostructures investigated at the time~\cite{seminaLocalizedExcitonsTrions2022}.

At about the same time, atomic physicists also became interested in a particle interacting with a Fermi sea of atoms. The simplest case involved an atom whose spin was \enquote{flipped} relative to the spins of the other atoms in the ensemble~\cite{zwierleinDirectObservationSuperfluid2006}. The theory of these systems developed independently, and the corresponding states were called \enquote{Fermi polarons} by analogy with solid-state physics (see the review~\cite{massignanPolaronsAtomicGases2026}). Of particular interest was the need to account for a bound state, which is effectively analogous to a trion or a tetron~\cite{chevyUniversalPhaseDiagram2006,klawunnFermiPolaronTwo2011,schmidtFermiPolaronsTwo2012}. The many-body wave-function ansatz proposed in Ref.~\cite{chevyUniversalPhaseDiagram2006} essentially reproduced the model wave function of Refs.~\cite{surisExcitonsTrionsModified2001,ossauOpticalProperties2D2003}.

Ideas from atomic physics returned to semiconductor physics with the emergence of truly two-dimensional materials, the transition-metal dichalcogenides, in which the binding energies of Coulomb complexes are much larger than in conventional semiconductors~\cite{wangColloquiumExcitonsAtomically2018,durnevExcitonsTrionsTwodimensional2018}. The discovery of trions in two-dimensional materials~\cite{makTightlyBoundTrions2013} and their subsequent study (see, for example, Refs.~\cite{ivchenko314,wagnerAutoionizationDressingExcited2020}) sparked vigorous debate over the most appropriate formalism for describing these effects, and some of Suris's results were rediscovered~\cite{sidlerFermiPolaronpolaritonsChargetunable2016,efimkinManybodyTheoryTrion2017,changCrossoverTrionholeComplex2018,ranaManybodyTheoryOptical2020}. In many situations, the simplified trion model and the more elaborate Suris tetron/Fermi polaron model give the same results~\cite{glazovOpticalPropertiesCharged2020}. For a number of effects, however, the response requires a many-body treatment~\cite{iakovlevFermiPolaronFine2023,iakovlevLongitudinaltransverseSplittingFine2024,yagodkinFermiPolaronsStraininduced2025}. The many-body approach proposed by R. A. Suris and developed in subsequent work provides an effective description of the energy spectrum of the system and of optical absorption effects, which are governed by the exciton spectral function. The emission spectra are more complicated because the Suris tetron can emit through two processes in the many-body system: direct recombination of the exciton component (possible only for states within the light cone) and \enquote{trion} recombination, in which resident carriers carry away the momentum of the complex~\cite{esserPhotoluminescenceRadiativeLifetime2000,zipfelElectronRecoilEffect2022}.

In this work, we develop a theory of emission (luminescence) from two-dimensional semiconductor systems in the trion spectral region within the Suris tetron model. We focus on the competition between direct emission and recoil, in which a resident electron carries away momentum and energy. We predict an emission feature above the excitation energy of the Suris tetron/Fermi polaron.

\section{Model}\label{sec:model}

We consider a two-dimensional exciton interacting with a Fermi sea of resident electrons. For simplicity, we retain only one active spin (or spin--valley) interaction channel. The more general case can be treated following Refs.~\cite{iakovlevFermiPolaronFine2023,iakovlevLongitudinaltransverseSplittingFine2024}. The situation considered here is typical of quantum-well structures based on III-V and II-VI semiconductors, $p$-type structures based on transition-metal dichalcogenide monolayers, or $n$-type structures based on molybdenum dichalcogenides. The density of electrons with a given spin projection (or in one valley) is $n_e=p_{\mathrm F}^2/(4\pi)$, where $p_{\mathrm F}$ is the Fermi wave vector. For a degeneracy of multiplicity $g$, the total electron density is $g n_e$.
% TRANSLATION NOTE: The accepted text lists p-type monolayers while the model uses resident electrons. Confirm whether an explicit reference to the electron-hole analogue is intended.
We treat the many-body system consisting of an exciton $+$ an electron Fermi sea in the approximation of one excited electron--hole pair (the Suris tetron, or Chevy ansatz). The corresponding many-body state, a Suris tetron or Fermi polaron with center-of-mass wave vector $\bk$, takes the form~\cite{surisExcitonsTrionsModified2001,
ossauOpticalProperties2D2003,chevyUniversalPhaseDiagram2006}:
\begin{align}
\label{eq:Chevy_ansatz}
\left|\Psi_{\bk}\right\rangle
={}&
\varphi_{\bk}X_{\bk}^{\dagger}\left|\mathrm{FS}\right\rangle
\notag\\
&+
\sum_{\substack{\bp,\bq\\ p>p_{\mathrm F},\ q<p_{\mathrm F}}}
F_{\bk}(\bp,\bq)
X_{\bk-\bp+\bq}^{\dagger}
 e_{\bp}^{\dagger}e_{\bq}
\left|\mathrm{FS}\right\rangle .
\end{align}
Here $|\mathrm{FS}\rangle$ is the state of the unperturbed Fermi sea, the operator $X_{\bk}^{\dagger}$ ($X_{\bk}$) creates (annihilates) an exciton with wave vector $\bm k$, and $e_{\bp}^{\dagger}e_{\bq}$ describes an electron--hole excitation of the Fermi sea ($e^\dagger_{\bm p}$ and $e_{\bm p}$ are the corresponding electron field operators). We neglect the internal structure of the exciton and accordingly disregard changes in its Bohr radius within the trion~\cite{ivchenko314,feyTheoryExcitonelectronScattering2020}. The variational amplitudes $\varphi_{\bk}$ and $F_{\bk}(\bp,\bq)$ correspond to the exciton component and the component with one electron--hole pair, respectively. All sums are subject to the restrictions
\begin{equation}
 p,p',\ldots>p_{\mathrm F},
 \qquad
 q,q',\ldots<p_{\mathrm F},
\end{equation}
The normalization condition for the variational state~\eqref{eq:Chevy_ansatz} is
\begin{equation}
\label{chevy:norm}
|\varphi_{\bk}|^2
+
\sum_{\substack{\bp,\bq\\p>p_{\mathrm F},\;q<p_{\mathrm F}}}
|F_{\bk}(\bp,\bq)|^2
=1.
\end{equation}
The exact wave function also contains states with two or more electron--hole excitations of the Fermi sea. Below, we use the standard Chevy approximation, which restricts the variational space to a single such pair~\cite{ossauOpticalProperties2D2003,chevyUniversalPhaseDiagram2006,schmidtFermiPolaronsTwo2012}. Restricting the variational space to states with one electron--hole pair usually yields highly accurate values for the energy and quasiparticle residue of a single Fermi polaron. This rapid convergence arises from the near cancellation of contributions from states with multiple electron--hole pairs~\cite{combescotNormalStateHighly2008,lanSingleImpurityIdeal2014}. The convergence of the corresponding variational expansion in two dimensions was investigated in Ref.~\cite{parishHighlyPolarizedFermi2013}.
 
To determine the parameters of the trial function~\eqref{eq:Chevy_ansatz}, we assume parabolic exciton and electron dispersions:
\begin{equation}
 \varepsilon_{\bk}^{X}=\frac{\hbar^{2}k^{2}}{2M_{X}},
 \qquad
 \varepsilon_{\bp}=\frac{\hbar^{2}p^{2}}{2m_{e}},
\end{equation}
where $M_X$ and $m_e$ are the translational masses of the exciton and electron, respectively. The energy of the state with one electron--hole pair can be written as
\begin{equation}
\label{eq:xi_def}
 \xi_{\bk}(\bp,\bq)
 =
 \varepsilon_{\bk-\bp+\bq}^{X}
 +\varepsilon_{\bp}-\varepsilon_{\bq}.
\end{equation}
Following the classic works~\cite{surisExcitonsTrionsModified2001,ossauOpticalProperties2D2003}, we describe the exciton--electron interaction by a wave-vector-independent attractive contact potential with coupling constant $U<0$. The normalization area is set to unity here and throughout. Projecting the many-body Schr\"odinger equation onto the states with an unexcited Fermi sea and with one electron--hole pair in expansion~\eqref{eq:Chevy_ansatz}, and subtracting the common Hartree shift ($Un_e$), we obtain~\cite{sidlerFermiPolaronpolaritonsChargetunable2016,glazovOpticalPropertiesCharged2020,iakovlevFermiPolaronFine2023,wagnerDiffusionExcitonsTwoDimensional2023,iakovlevLongitudinaltransverseSplittingFine2024}
\begin{subequations}
\label{eq:projected_equations}
\begin{align}
 &\varepsilon_{\bk}^{X}\varphi_{\bk}
 +
 U\sum_{\bp,\bq}F_{\bk}(\bp,\bq)
 =
 E_{\bk}\varphi_{\bk},
 \label{eq:phi_raw}
 \\
  &\xi_{\bk}(\bp,\bq)F_{\bk}(\bp,\bq)
 +U\varphi_{\bk}
 +U\sum_{\bp'}F_{\bk}(\bp',\bq)
 \notag\\
 &\quad -U\sum_{\bq'}F_{\bk}(\bp,\bq')
 =
  E_{\bk}F_{\bk}(\bp,\bq).
 \label{eq:F_raw}
\end{align}
\end{subequations}
The minus sign before the last sum in Eq.~\eqref{eq:F_raw} arises from the fermionic permutation of operators for hole scattering. The sign of the sum over $\bp'$ is positive.
To solve the resulting system, we introduce the auxiliary quantities
\begin{subequations}
\begin{align}
\label{eq:theta_Phi_def}
 \Xi_{\bk}(\bq)
 &\equiv
 \varphi_{\bk}
 +\sum_{\bp'}F_{\bk}(\bp',\bq),
 \\
 \Phi_{\bk}(\bp)
 &\equiv
 \sum_{\bq'}F_{\bk}(\bp,\bq').
\end{align}
\end{subequations}
From Eq.~\eqref{eq:F_raw}, we obtain
\[
 F_{\bk}(\bp,\bq)
 =
 \frac{U\left[\Xi_{\bk}(\bq)-\Phi_{\bk}(\bp)\right]}
 {E_{\bk}-\xi_{\bk}(\bp,\bq)}.
\]
As is well known, in two-dimensional systems with a contact interaction, the sum over $\bp'$ that arises upon substituting $F_{\bm k}(\bm p',\bm q)$ into Eq.~\eqref{eq:theta_Phi_def} diverges logarithmically~\cite{landauQuantumMechanicsNonRelativistic1977}, whereas the sum over hole states is restricted to the Fermi disk. To logarithmic accuracy, we neglect the regular contribution $\Phi_{\bk}$ relative to the divergent one. Treating the exciton as a single particle requires the conditions
\begin{equation}
E_{\mathrm F}\ll E_X, \quad a_X \ll p_{\rm F}^{-1}.
\end{equation}
Here $E_X$ is the ultraviolet cutoff energy (of the order of the exciton binding energy), and $a_X$ is the exciton Bohr radius ($1/a_X$ sets the wave-vector cutoff scale).
Rearranging gives
\begin{equation}
\label{eq:theta_Tmatrix}
 \Xi_{\bk}(\bq)
 =
 \frac{\varphi_{\bk}}
 {1-U\displaystyle\sum_{\bp'}
 \left[E_{\bk}-\xi_{\bk}(\bp',\bq)\right]^{-1}}.
\end{equation}
Introducing the $T$ matrix (scattering matrix) for exciton--electron scattering at a fixed hole state, we write
\begin{equation}
\begin{aligned}
\label{T:matrix}
T_{\bm k}(\bm q; E_{\bm k}) &= \frac{U}{1-U\displaystyle\sum_{\bp}
 \left[E_{\bk}-\xi_{\bk}(\bp,\bq)+\mathrm i0\right]^{-1}},\\
F_{\bm k}(\bm p, \bm q) &= \frac{\varphi_{\bm k} T_{\bm k}(\bm q; E_{\bm k})}{E_{\bm k} - \xi_{\bk}(\bp,\bq)},
\end{aligned}
\end{equation}
where we have included $+i0$ in the denominator to ensure causality.

The sum over electron states above the Fermi surface in the logarithmic approximation is
\begin{equation}
\label{eq:S_kq}
S_{\bk}(\bq)
\equiv
\sum_{p>p_{\rm F}}
\frac{1}{E_{\bk}-\xi_{\bk}(\bp,\bq)+\mathrm{i}0}
\simeq
-\mathcal D\ln\frac{E_X}{\mathcal E_{\bk}(\bq)},
\end{equation}
where $\mathcal D$ is the two-dimensional density of states for the relative motion of the exciton and electron with reduced mass $\mu$:
\begin{equation}
\mathcal D=\frac{\mu}{2\pi\hbar^2},
\qquad
\mu=\frac{m_eM_X}{m_e+M_X}.
\end{equation}
The quantity $\mathcal E_{\bk}(\bq)$ depends on the energy and the total wave vector of the exciton--electron pair. Integration over $\bp$ yields
\begin{align}
\mathcal E_{\bm k}(\bm q)
&=
\frac{1}{2}
\Bigg[
E_F^{(\mathrm{rel})}
+
\mathcal E_{\bm k}^{(0)}(\bm q)
-
E_0^{\rm rel}(\bm k,\bm q)
\nonumber\\
&\quad
+
\biggl\{
\left[
E_F^{(\mathrm{rel})}
+
\mathcal E_{\bm k}^{(0)}(\bm q)
-
E_0^{\rm rel}(\bm k,\bm q)
\right]^2\notag\\
&\qquad\quad +
4\mathcal E_{\bm k}^{(0)}(\bm q)
E_0^{\rm rel}(\bm k,\bm q)
\biggr\}^{1/2}
\Bigg],
\label{eq:Ekq}
\end{align}
where
\begin{equation}
\mathcal E_{\bk}^{(0)}(\bq)
=
\frac{\hbar^2|\bk+\bq|^2}{2(M_X+m_e)}
-E_{\bk}-\frac{\hbar^2q^2}{2m_e}-\mathrm{i}0,
\end{equation}
and the quantity $E_0^{\rm rel}(\bk,\bq)$ is determined by the total wave vector $\bk+\bq$ of the pair:
\begin{equation}
\begin{aligned}
E_0^{\rm rel}(\bk,\bq)
&=
\frac{\hbar^2}{2\mu}
\left(\frac{m_e}{M_X+m_e}\right)^2|\bk+\bq|^2\\
&=
\frac{\hbar^2m_e}{2M_X(M_X+m_e)}|\bk+\bq|^2.
\end{aligned}
\end{equation}
The square-root branch in Eq.~\eqref{eq:Ekq} is selected by analytic continuation from the region of bound states (the energy $\mathcal E_{\bk}^{(0)}(\bq)$ must have a negative imaginary part). The energy $E_{\mathrm F}^{(\mathrm{rel})}$ is related to the electron Fermi energy $E_{\mathrm F}$ by
\begin{equation}
E_{\mathrm F}^{(\mathrm{rel})}
=\frac{\hbar^2p_{\mathrm F}^2}{2\mu}
=\frac{m_e}{\mu}E_{\mathrm F},
\qquad
E_{\mathrm F}^{e}\equiv E_{\mathrm F}
=\frac{\hbar^2p_{\mathrm F}^2}{2m_e}.
\end{equation}

Following the standard renormalization approach, we express the coupling constant $U$ in terms of the trion binding energy $E_T>0$. In the absence of the Fermi sea, the pole of the $T$ matrix at zero total wave vector of the pair satisfies $1-US(-E_T)=0$. Using Eq.~\eqref{eq:S_kq}, we obtain
\begin{equation}
\label{eq:ET}
E_T=E_X\exp\!\left(\frac{1}{U\mathcal D}\right),
\end{equation}
with
\begin{equation}
T_{\bk}(\bq;E_{\bk})=\frac{1}{\mathcal D\ln[E_T/\mathcal E_{\bk}(\bq)]},
\label{eq:T:pol}
\end{equation}
and the self-consistent equation for the Fermi polaron energy takes the form
\begin{equation}
\label{eq:polaron_ET}
E_{\bk}
=
\varepsilon_{\bk}^{X}
+
\frac{1}{\mathcal D}
\sum_{q<p_{\mathrm F}}
\frac{1}{\ln\!\left[E_T/\mathcal E_{\bk}(\bq)\right]}.
\end{equation}

The same equation can be obtained from the position of the pole of the retarded exciton Green function, whose self-energy is
\begin{equation}
\label{eq:Sigma_FP_common}
\Sigma_X^R(E,\bk)
=
\int_{q<p_{\mathrm F}}
\frac{d^2q}{(2\pi)^2}\,T_{\bk}(\bq;E).
\end{equation}

To construct the spectral function, we account for phenomenological broadening by analytic continuation $E\to E+\mathrm{i}\Gamma_X$. The retarded exciton Green function and the corresponding spectral function are then given by
\begin{equation}
\begin{aligned}
\label{eq:G_FP_common}
G_X^R(E,\bk)
&=
\frac{1}{
E+\mathrm{i}\Gamma_X-\varepsilon_{\bk}^{X}
% TRANSLATION NOTE: The accepted equation has the punctuation sequence ".,", retained below.
-\Sigma_X(E+\mathrm{i}\Gamma_X,\bk)}.,
\\
A_X(E,\bk)&=-\frac{1}{\pi}\operatorname{Im}G_X^R(E,\bk),
\end{aligned}
\end{equation}
where $\Gamma_X$ is the phenomenological half-width of the exciton line. In the limit $\Gamma_X\to0$, the condition $E_{\bk}=\varepsilon_{\bk}^{X}+\Sigma_X^R(E_{\bk},\bk)$ for an isolated pole coincides with Eq.~\eqref{eq:polaron_ET}.

\begin{figure*}[t]
\centering\includegraphics[width=0.82\textwidth]{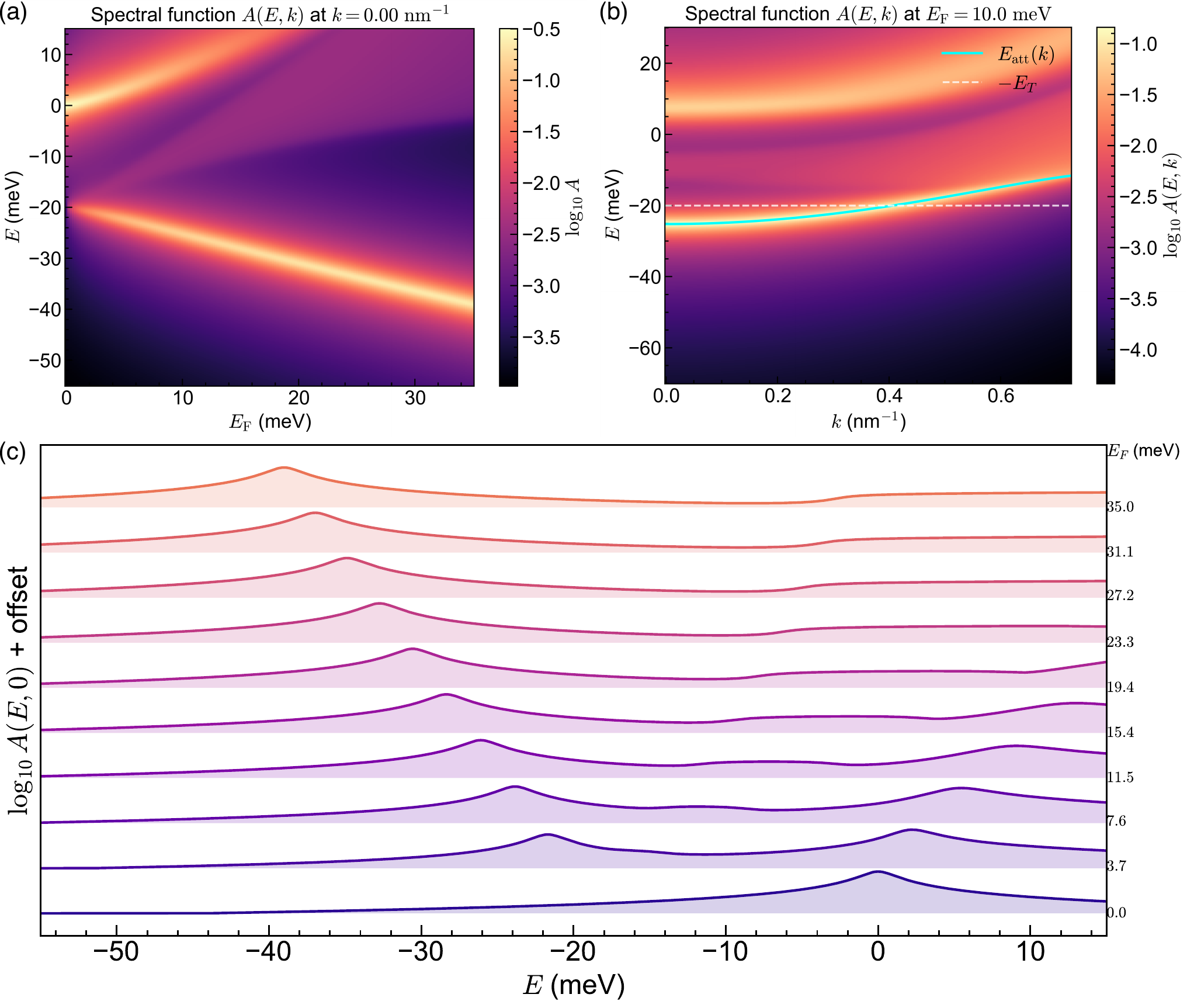}
\caption{Exciton spectral function calculated by the variational method. (a) As a function of $E_{\rm F}$ at fixed $\bm k=0$. (b) As a function of $\bm k$ at fixed $E_{\rm F}=10$~meV. The cyan curve shows the numerically calculated dispersion of the attractive polaron. (c) Spectral functions at $k=0$ calculated for several values of $E_{\rm F}$. The trion binding energy is $E_T=20$~meV, and the electron and hole effective masses are taken to be $m_e = m_h=0.4m_0$, where $m_0$ is the free-electron mass. In the color maps, the effective exciton broadening in the limit $E_{\rm F} \to 0$ is taken to be $\Gamma_X=1$~meV.}\label{fig:spectral}
\end{figure*}

Figure~\ref{fig:spectral} shows the spectral function $A_X(E,\bm k)$. Energy is measured from the exciton energy at zero resident electron density. The numerical calculations use $m_e=0.4m_0$, $M_X=0.8m_0$, and hence $M_T=M_X+m_e=1.2m_0$, where $m_0$ is the free-electron mass. The trion binding energy is taken to be $E_T=20$~meV. Panel (a) shows the spectral function at $k=0$ as a function of the Fermi energy, and panel (b) shows it as a function of wave vector at fixed Fermi energy. Selected cuts through panel (a) are shown in panel (c).
The spectrum exhibits the following features, whose physical interpretation was given in Ref.~\cite{ossauOpticalProperties2D2003}. The two main peaks, evolving from $E=0$ and $E=-E_T$, correspond to the exciton and trion in the limit of zero carrier density. These states can be interpreted as Fermi polaron states because model~\eqref{eq:Chevy_ansatz} accounts for excitation of the Fermi sea (analogous to lattice deformation in the polaron problem).
The higher-energy state corresponds to an exciton weakly \enquote{dressed} by Fermi-sea excitations ($|\varphi_{\bm k}| \approx 1$ in Eq.~\eqref{eq:Chevy_ansatz}), and the lower-energy state corresponds to the Suris tetron ($|\varphi_{\bm k}| \ll 1$). These states are also called the repulsive and attractive Fermi polarons. A weaker feature is discernible between the polaron branches and is associated with the continuum of an unbound trion and a hole in the Fermi sea (sometimes informally called the \enquote{Suris brick}).
At $k=0$, the repulsive polaron energy increases and the attractive polaron energy decreases as $E_{\rm F}$ increases. At fixed $E_{\rm F}=10$~meV, the energies of both resonances increase with $k$. The exciton and trion branches can be said to repel each other because of the presence of the Fermi sea. Simplified models that describe these effects have been given in a number of works (see, for example, Refs.~\cite{voronovResonanceLightReflection2003,glazovOpticalPropertiesCharged2020,wagnerAutoionizationDressingExcited2020,imamogluExcitonPolaronsTwodimensional2021,vantuanExcitonsPeriodicPotentials2023}).

\begin{figure}[ht]
\centering\includegraphics[width=\columnwidth]{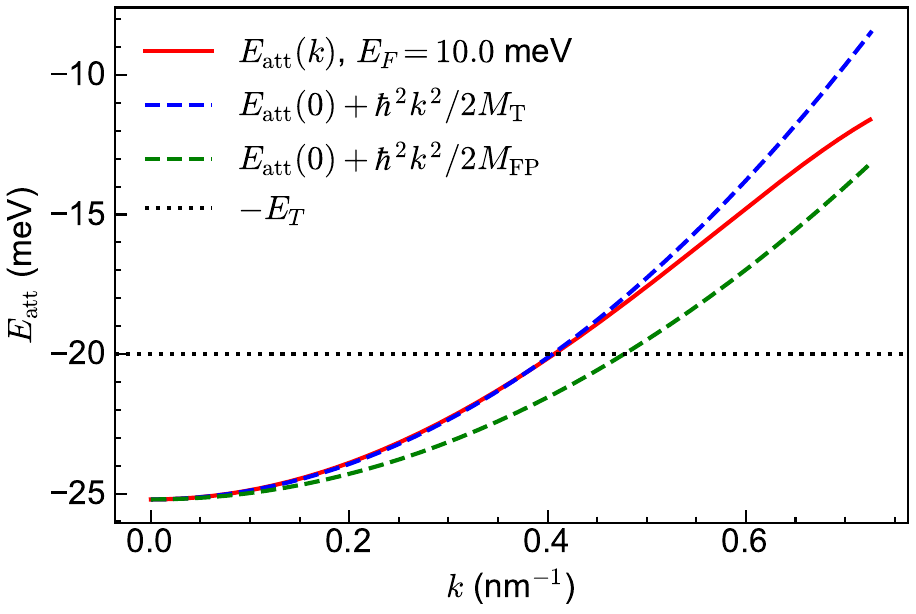}
\caption{Dispersion of the attractive Fermi polaron (Suris tetron) as a function of wave vector $\bm k$, calculated by the variational method at $E_{\rm F}=10$~meV. The additional curves show parabolic approximations using the effective masses of the trion and the Fermi polaron. The agreement between the calculated dispersion and the parabolic dispersion obtained with the trion mass at the chosen parameters is coincidental.}\label{fig:disper}
\end{figure}

In Fig.~\ref{fig:disper}, the dispersion $E_{\rm att}(k)$ (solid red curve) is compared with the parabolas $E_{\rm att}(0)+\hbar^2k^2/(2M)$ for the trion mass $M=M_T = M_X + m_e$ (blue) and the polaron effective mass $M=M_{\rm FP}$ (green), where~\cite{iakovlevLongitudinaltransverseSplittingFine2024}
$$M_{\rm FP}=\frac{M_T}{1-\dfrac{m_e}{M_X}\left[e^{(M_X/M_T)^2}-1\right]}
\approx 4.16 m_e.$$
The close agreement between the numerically calculated dispersion $E_{\rm att}(k)$ and the \enquote{trion} parabola at the chosen parameters is specific to those parameters. As $k$ increases, the dispersion becomes nonparabolic and lies between the two approximations. The numerical calculation shows that at some $k=k_{\rm max}$ the discrete polaron state merges with the trion--hole continuum and ceases to be an isolated pole, as shown in Fig.~\ref{fig:spectral}(b). This effect is discussed below in connection with the luminescence spectrum.

\section{Luminescence Spectrum}

The spectral function obtained in the preceding section describes the absorption spectrum of the many-body system without accounting for the self-consistent effect of the electromagnetic field generated by the polarons on their energy. Strictly speaking, the absorptance of a two-dimensional system is proportional to $A_X(\hbar\omega,0)$ at normal incidence ($\bm k=0$, where $\omega$ is the photon frequency) in the regime $\Gamma_X\gg\Gamma_0$, where $\Gamma_0$ is the radiative damping of the exciton~\cite{ivchenko225,glazovExcitonFineStructure2014}. For the Suris tetron/attractive polaron, this regime generally applies because $\Gamma_X\sim1$~meV considerably exceeds its radiative damping, which is of the order of $(E_{\rm F}/E_T)\Gamma_0$. In general, the emission spectrum need not follow the absorption spectrum. In absorption, the optical operator directly creates only the exciton component of the state $|\Psi_{\bm k}\rangle$ in Eq.~\eqref{eq:Chevy_ansatz}. Two channels are possible in luminescence: direct recombination of the exciton component, which leaves the Fermi sea unperturbed (possible only at $\bm k=0$ if the in-plane photon momentum is neglected), and recombination with recoil, which leaves an electron--hole excitation carrying away the polaron momentum~\cite{esserPhotoluminescenceRadiativeLifetime2000,zipfelElectronRecoilEffect2022}.
% TRANSLATION NOTE: The absorption paragraph writes A_X(\hbar\omega,0), while E in the spectral-function section is measured from the bare exciton energy. Confirm whether the first argument here is meant as an absolute energy or as the corresponding detuning.
For direct recombination without recoil,
\begin{equation}
\Omega=E_0,
\end{equation}
where $E_0\equiv E_{\bm k=0}$ is the energy of the Fermi polaron at zero wave vector. Here and below, for brevity, we use $\Omega\equiv\hbar\omega-E_X^{\rm opt}$ for the photon energy measured from the optical transition energy $E_X^{\rm opt}$ of the exciton in the absence of the Fermi sea. For recombination with recoil, the conservation laws for momentum and energy are
\begin{subequations}
\label{eq:cons:laws}
\begin{equation}
\label{pkq}
\bm p=\bm k+\bm q,
\end{equation}
\begin{equation}
\label{conservation}
\Omega
=E_{\bm k}-\varepsilon_{\bm p}+\varepsilon_{\bm q}
=E_{\bm k}-\varepsilon_{\bm k+\bm q}+\varepsilon_{\bm q},
\end{equation}
\end{subequations}
As shown below, $\Omega$ can be either greater or less than $E_0$. Using Fermi's golden rule, the contributions to the luminescence intensity from direct processes ($I_1(\Omega)$) and recoil processes ($I_2(\Omega)$) can be written as
\begin{subequations}
\label{eq:PL}
\begin{align}
I_1(\Omega)
&=
|\varphi_0|^2 N_0^{\rm FP}
\frac{\Gamma_{\rm X}}
     {\pi\left[(\Omega-E_0)^2+\Gamma_{\rm X}^2\right]},
\label{eq:I_FP_direct}\\
I_2(\Omega)
&=
\sum_{\substack{\bm k,\bm q\\
                q<p_{\rm F},\;|\bm k+\bm q|>p_{\rm F}}}
N_{\bm k}^{\rm FP}
\left|F_{\bm k}(\bm k+\bm q,\bm q)\right|^2
\notag\\
&\quad\times\delta\!\left(
\Omega-E_{\bm k}
+\varepsilon_{\bm k+\bm q}-\varepsilon_{\bm q}
\right), 
\label{eq:I_FP_recoil}\\
I_{\rm tot}(\Omega)
&=I_1(\Omega)+I_2(\Omega).
\end{align}
\end{subequations}
Here $N_{\bm k}^{\rm FP}$ is the occupation of the polaron state with wave vector $\bm k$. A common factor containing the optical matrix element and coefficients that vary slowly with frequency is omitted. Direct recombination is described by a Lorentzian with half-width $\Gamma_{\rm X}$, and we neglect the difference between the nonradiative broadenings of the exciton and tetron. Additional homogeneous broadening of the recoil contribution is neglected, so energy conservation in Eq.~\eqref{eq:I_FP_recoil} is represented by a $\delta$ function. The intensities of the two processes add because the final states of the Fermi sea are orthogonal.
In our idealized model, direct recombination is the contribution from states at $\bk=0$. For real structures, the corresponding contributions should be integrated over all $\bm k$ within the light cone with the appropriate weights.

The recoil contribution can be simplified by integrating over the angle $\theta$ between $\bk$ and $\bq$. We write the electron dispersion as
\begin{equation}
\varepsilon_{\bp}=\alpha_e p^2,
\qquad
\alpha_e=\frac{\hbar^2}{2m_e},
\end{equation}
and use the fact that, for $k,q>0$, energy conservation fixes the cosine of the angle $\theta$ between $\bk$ and $\bq$ according to
\begin{equation}
\label{eq:x_kq}
\cos\theta\equiv x_{\bk q}(\Omega)
=
\frac{
E_{\bk}-\Omega-\alpha_e k^2
}{
2\alpha_e kq
}.
\end{equation}
For $|x_{kq}|<1$, angular integration yields the factor $1/[\alpha_e kq\sqrt{1-x_{kq}^2}]$, which accounts for both roots. The magnitude of the electron wave vector is given by
\begin{equation}
\label{eq:p_on_shell}
p_{kq}^2
=
q^2+\frac{E_{\bk}-\Omega}{\alpha_e}.
\end{equation}
The condition $p_{kq}>p_{\rm F}$ sets the lower integration bound through $q>q_{\rm P}$, where
\begin{equation}
q_{\rm P}(k,\Omega)
=
\sqrt{
\max\left[
0,\,
p_{\rm F}^2
-
\frac{
E_{\bk}-\Omega
}{
\alpha_e
}
\right]
},\label{eq:Pauli:1}
\end{equation}
and the restriction $|x_{kq}|<1$ on the cosine at $k>0$ is equivalent to $q>q_{\rm kin}$, where
\begin{equation}
q_{\rm kin}(k,\Omega)
=
\frac{
\left|
E_{\bk}-\Omega-\alpha_e k^2
\right|
}{
2\alpha_e k
}.
\end{equation}
With these restrictions, the lower integration limit for the wave vector of the hole in the Fermi sea is
\begin{equation}
\label{eq:qmin}
q_{\min}(k,\Omega)
=
\max\left[
q_{\rm kin}(k,\Omega),
q_{\rm P}(k,\Omega)
\right].
\end{equation}
For an isotropic distribution $N_{\bk}^{\rm FP}=N_k^{\rm FP}$, angular integration thus gives
\begin{equation}
\begin{aligned}
I_2(\Omega)
&=
\frac{m_e}{4\pi^3\hbar^2}
\int_0^\infty dk\, N_k^{\rm FP}\\
&\quad\times\int_{q_{\min}(k,\Omega)}^{p_{\rm F}}dq\,
\frac{
\left.
\left|
F_{\bk}(\bk+\bq,\bq)
\right|^2
\right|_{\cos\theta=x_{\bk q}}
}{
\sqrt{1-x_{\bk q}^2}
}.
\label{eq:I2_reduced}
\end{aligned}
\end{equation}
The integral over $q$ is evaluated for $q_{\min}(k,\Omega)<p_{\rm F}$. If this condition fails, the given $k$ contributes nothing to the recoil recombination spectrum.

\begin{figure*}[t]
\centering\includegraphics[width=0.82\textwidth]{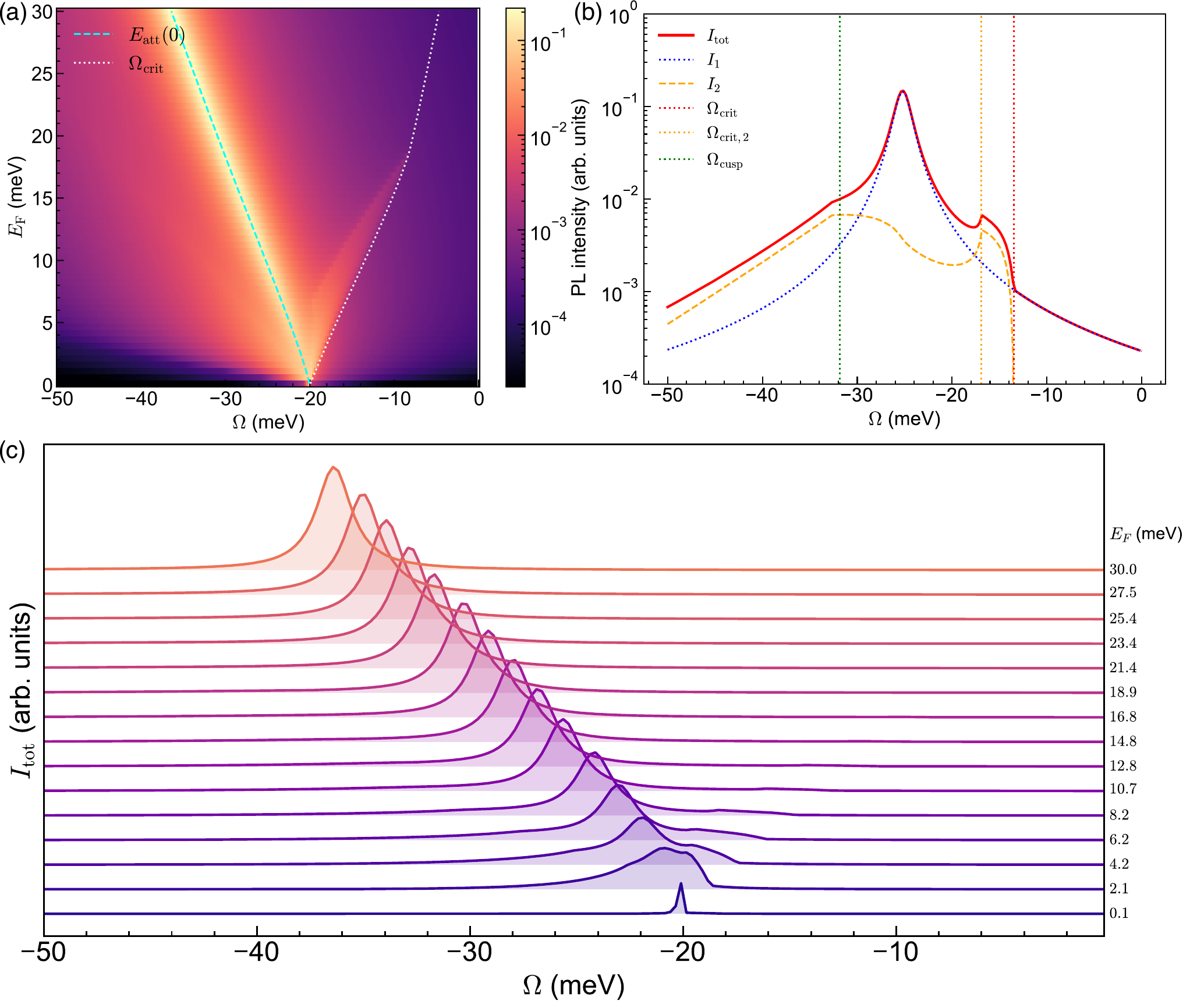}
\caption{Photoluminescence spectrum of the Fermi polaron at $k_B T=3$~meV. (a) Total spectrum $I_{\rm tot}(\Omega)=I_1(\Omega)+I_2(\Omega)$ as a function of the Fermi energy. The lines indicate the position of the maximum of $I_1$ and the upper critical energy $\Omega_{\rm crit}$~\eqref{eq:Omega_crit_global}, which determines the position of the high-energy feature in the spectrum (see text). (b) Spectrum at $E_{\rm F}=10$~meV and its decomposition into the contributions from direct recombination $I_1$ and recombination with recoil $I_2$. All critical energies are marked. (c) Luminescence spectrum on a linear scale for several representative values of $E_{\rm F}$. The curves are vertically offset for clarity.}
\label{fig:recoil:0}
\end{figure*}

\begin{figure*}[t]
\includegraphics[width=\textwidth]{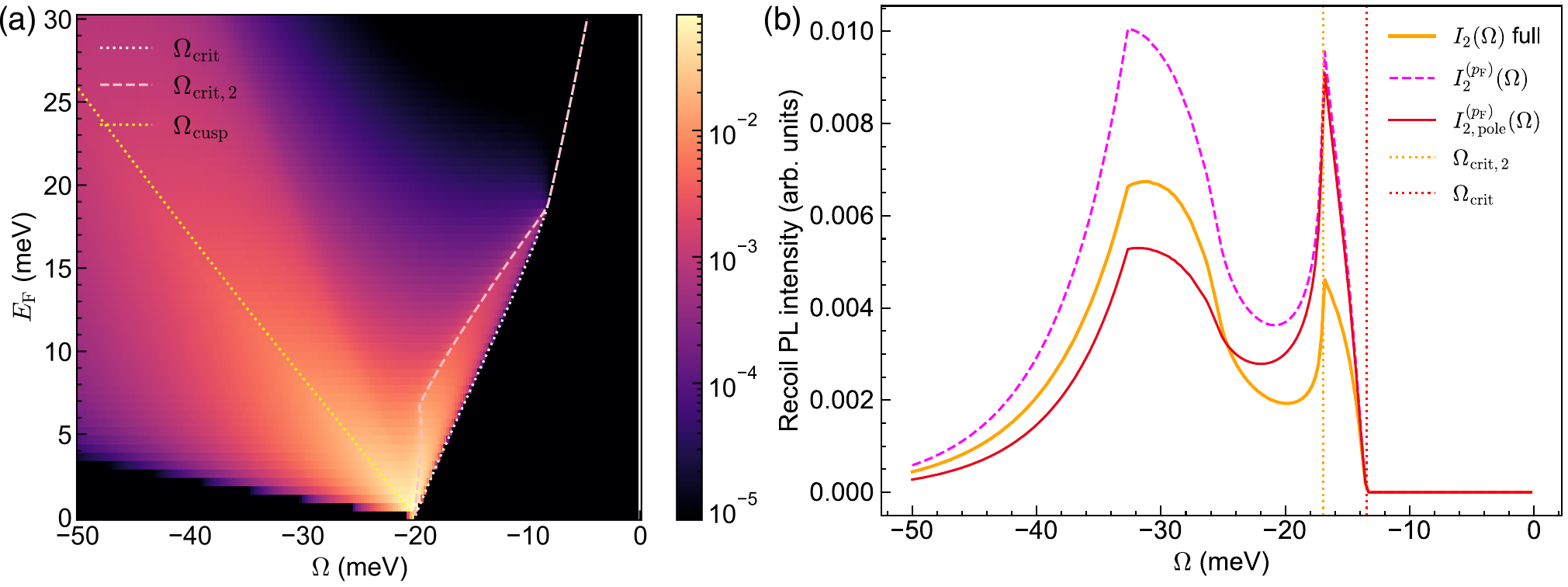}
\caption{ 
Contribution of recombination with recoil to the photoluminescence spectrum at $k_B T=3$~meV. Left: spectrum $I_2(\Omega)$ as a function of the Fermi energy. The lines show the critical energies $\Omega_{\rm crit}$~\eqref{eq:Omega_crit_global} and $\Omega_{\rm crit,2}$~\eqref{eq:Omega_crit_2_def}, which determine the boundaries of the high-energy feature, and the position of the cusp $\Omega_{\rm cusp}$~\eqref{Omega:cusp} (see text). Right: spectrum $I_2(\Omega)$ at $E_{\rm F}=10$~meV and its semianalytical approximations. The curve $I_2^{(p_{\rm F})}(\Omega)$ is calculated from Eq.~\eqref{eq:I2_pF} using the $T$ matrix~\eqref{eq:T_pF}, and the curve $I_{2,\rm pole}^{(p_{\rm F})}(\Omega)$ is calculated from the same equation using the pole approximation~\eqref{eq:Tpole} for the $T$ matrix.
}\label{fig:recoil}
\end{figure*}

Figure~\ref{fig:recoil:0}(a,c) shows the calculated luminescence spectra at various Fermi energies. Panel (b) shows a separate spectrum at $E_{\rm F}=10$~meV together with its components. The numerical calculation used a nondegenerate polaron distribution
\begin{equation}
N_k^{\rm FP}\propto
\exp\left(-\frac{E_k}{k_BT}\right),
\end{equation}
where $T$ is the temperature. The spectrum has a peak at the energy of the Suris tetron/attractive polaron at zero wave vector, $E_{\rm att}(k=0)$, and a weak cusp at
\begin{equation}
\label{Omega:cusp}
\Omega_{\rm cusp} = E_{p_{\rm F}} - E_{\rm F} < E_{\rm att}(0).
\end{equation}
This cusp is associated with the particular limiting configuration $q=0$, $k=p_{\rm F}$, for which $q_{\rm kin}=q_{\rm P}=0$. The spectrum also exhibits a feature at $\Omega>E_{\rm att}(0)$.
For clarity, the recoil recombination contribution $I_2(\Omega)$ is shown separately in Fig.~\ref{fig:recoil}.
The low-energy part of the spectrum, $\Omega\lesssim \Omega_{\rm cusp}$, can be interpreted using the classical picture of recombination with recoil and is consistent with the results of Ref.~\cite{zipfelElectronRecoilEffect2022}. In this region, the spectrum at negative values $\Omega<\Omega_{\rm cusp}$ reflects the occupation of polaron states with $k\ne 0$. Both the energy distribution of the polarons and the energy dependence of the radiative recombination matrix element determine the shape of the spectral wing~\cite{zipfelElectronRecoilEffect2022}.
The pronounced high-energy feature lies close to the energy range of states consisting of an uncorrelated trion and a hole in the Fermi sea (the \enquote{Suris brick}) and can, in general, overlap with emission from these states. This feature calls for a separate analysis, presented below in Secs.~\ref{sec:kin} and \ref{sec:approx}.

Figure~\ref{fig:recoil:0} shows that at low Fermi energies, recombination with recoil dominates the spectra. As $E_{\rm F}$, and thus the resident carrier density, increases, the contribution from direct polaron recombination becomes more prominent.

\subsection{Kinematics of Recombination with Recoil Near the Upper Spectral Edge}\label{sec:kin}
The emission boundaries for a Fermi polaron state at fixed $k$ follow from Eq.~\eqref{conservation} subject to $q<p_{\rm F}$ and $p=|\bk+\bq|>p_{\rm F}$. For $k>2p_{\rm F}$, the maximum photon energy is reached in the limit $q\to p_{\rm F}$, $\cos\theta=-1$. For $0<k\leq2p_{\rm F}$, both electron states with wave vectors $\bm p$ and $\bm q$ can lie arbitrarily close to the Fermi surface, and the minimum recoil energy tends to zero. The upper spectral boundary is therefore given by
\begin{subequations}
\begin{equation}
\Omega_{\rm upper}(k)
=
E_k
-
\max
\left[
0,\,
\alpha_e k(k-2p_{\rm F})
\right].
\label{eq:Omega_upper}
\end{equation}
The lower boundary corresponds to $q\to p_{\rm F}$ and $\cos\theta=1$:
\begin{equation}
\Omega_{\rm lower}(k)
=
E_k
-
\alpha_e k(k+2p_{\rm F}).
\label{eq:Omega_lower}
\end{equation}
For each attractive polaron/Suris tetron state with $0<k\leq k_{\max}$, recombination with recoil is kinematically allowed in the energy interval
\begin{equation}
\Omega_{\rm lower}(k)
<
\Omega
<
\Omega_{\rm upper}(k).
\label{eq:allowed_recoil_interval}
\end{equation}
\end{subequations}
At $k=0$, both boundaries coincide with $E_0$, and the allowed interval vanishes because $\bm p=\bm q$ is incompatible with the requirements $p>p_{\rm F}$ and $q<p_{\rm F}$. Only direct recombination without recoil is then allowed.

\begin{figure}[htbp]
\centering\includegraphics[width=\columnwidth]{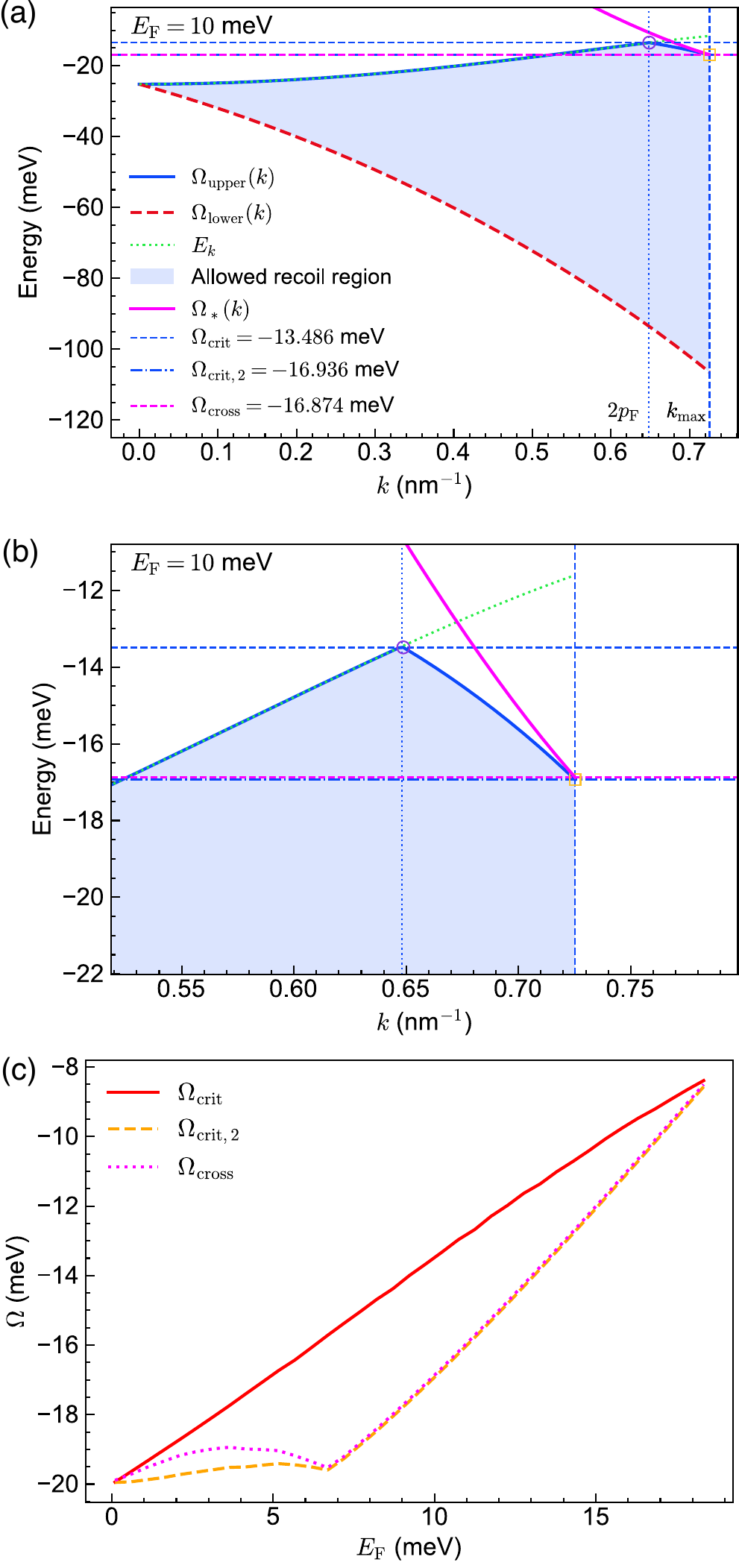}
\caption{Boundaries for recombination with recoil. Upper panels: region of allowed transitions in $(k,\Omega)$ coordinates at $E_{\rm F}=10$~meV. The right panel shows a close-up near the upper spectral boundary. The shaded region is bounded by the curves $\Omega_{\rm upper}(k)$ and $\Omega_{\rm lower}(k)$. Also shown are the attractive polaron dispersion $E_k$, the line $\Omega_*(k)$ [Eq.~\eqref{eq:Omega*}], and the characteristic energies $\Omega_{\rm crit}$ [Eq.~\eqref{eq:Omega_crit_global}], $\Omega_{\rm crit,2}$ [Eq.~\eqref{eq:Omega_crit_2_def}], and $\Omega_{\rm cross}$ [Eq.~\eqref{eq:Omega_cross}]. The vertical lines mark $k=2p_{\rm F}$ and $k=k_{\max}$. Lower panel: $\Omega_{\rm crit}$ (solid red line), $\Omega_{\rm crit,2}$ (dashed orange line), and $\Omega_{\rm cross}$ (dotted magenta line) as functions of Fermi energy. The curves are shown for parameters for which the endpoint of the polaron branch satisfies $k_{\max}>2p_{\rm F}$.}\label{fig:boundaries}
\end{figure}

Figure~\ref{fig:boundaries}(a) shows the allowed region for recoil processes in energy--wave-vector space at $E_{\rm F}=10$~meV. For $k\leq2p_{\rm F}$, the upper boundary coincides with $E_k$. At larger $k$, it lies lower because the minimum recoil energy is nonzero. The upper edge of the recoil recombination spectrum is determined by the maximum of $\Omega_{\rm upper}(k)$ over the entire attractive polaron branch:
\begin{equation}
\Omega_{\rm crit}
=
\max_{0\leq k\leq k_{\max}}
\Omega_{\rm upper}(k).
\label{eq:Omega_crit_global}
\end{equation}
Let $k_{\rm crit}$ be the wave vector at which this maximum is attained. For a smooth interior maximum, the following conditions hold:
\begin{equation}
\Omega_{\rm upper}(k_{\rm crit})
=
\Omega_{\rm crit},
\qquad
\left.
\frac{d\Omega_{\rm upper}}{dk}
\right|_{k=k_{\rm crit}}
=0.
\label{eq:kcrit_condition}
\end{equation}
If the maximum occurs at an endpoint of the interval or at a kink, the zero-derivative condition generally does not apply. In general, $k_{\rm crit}$ differs from $k_{\max}$, the endpoint of the polaron branch where the Fermi polaron dispersion merges with the trion--hole continuum. The second characteristic energy is the value of the upper kinematic boundary at the endpoint of the attractive polaron branch:
\begin{equation}
\Omega_{\rm crit,2}
=
\Omega_{\rm upper}(k_{\max}).
\label{eq:Omega_crit_2_def}
\end{equation}
For $k_{\max}>2p_{\rm F}$, we have $\Omega_{\rm crit,2}=E_{k_{\max}}-\alpha_e k_{\max}(k_{\max}-2p_{\rm F})$. In the interval $\Omega_{\rm crit,2}<\Omega<\Omega_{\rm crit}$, the equation $\Omega_{\rm upper}(k)=\Omega$ has two roots $k_-(\Omega)<k_+(\Omega)<k_{\max}$ that bound the allowed region. At $\Omega=\Omega_{\rm crit,2}$, the upper root reaches $k_{\max}$. As the energy decreases further near this boundary, the endpoint of the polaron branch becomes the upper limit. Thus, as the energy passes through $\Omega_{\rm crit,2}$ from above, the bounds of the accessible wave-vector interval change as follows:
\begin{equation}
[k_-(\Omega),k_+(\Omega)]
\longrightarrow
[k_-(\Omega),k_{\max}].
\label{eq:k_interval_topology_change}
\end{equation}
The fixed limit $k_{\max}$ replaces the energy-dependent upper bound $k_+(\Omega)$. This change is the kinematic origin of the spectral feature at $\Omega_{\rm crit,2}$, and its intensity also depends on the transition matrix element.

Figure~\ref{fig:boundaries}(b) shows that the interval between $k_-$ and $k_+$ shrinks to zero as $\Omega\to\Omega_{\rm crit}$, and that the upper wave-vector bound reaches $k_{\max}$ as the energy is lowered to $\Omega_{\rm crit,2}$.

\subsection{Approximate Description of the Feature in the Luminescence Spectrum}\label{sec:approx}

To obtain approximate expressions for the luminescence spectrum due to recoil, we express the matrix element in Eq.~\eqref{eq:I_FP_recoil} in terms of the electron--exciton scattering $T$ matrix. In recombination with recoil, the in-plane wave vector of the recombining exciton is zero, so on the surface defined by energy conservation we have $
 E_{\bm k}-\varepsilon_{\bm k+\bm q}+\varepsilon_{\bm q}
 =E_{\bk}-\xi_{\bk}(\bk+\bq,\bq)=\Omega$.
Using Eq.~\eqref{T:matrix}, we obtain
\begin{equation}
\label{eq:F:T}
\left|F_{\bk}(\bk+\bq,\bq)\right|^2{}
=
\frac{Z_k}{\Omega^2}
\left|T_{\bk}(\bq;E_{\bk})\right|^2.
\end{equation}
The quantity $Z_k=|\varphi_{\bk}|^2$ is the quasiparticle residue of the exciton Green function and gives the weight of the exciton component in the normalized polaron state. Substituting Eq.~\eqref{eq:F:T} into Eq.~\eqref{eq:I2_reduced} yields
\begin{equation}
\begin{aligned}
I_2(\Omega)
&=
\frac{1}{8\pi^3\alpha_e \Omega^2}
\int_0^\infty dk\,N_k^{\rm FP} Z_k\\
&\quad\times\int_{q_{\min}(k,\Omega)}^{p_{\rm F}}dq\,
\frac{
\left.
\left|T_{\bk}(\bq;E_{\bk})\right|^2
\right|_{\cos\theta=x_{kq}(\Omega)}
}{
\sqrt{1-x_{kq}^2(\Omega)}
}.
\label{eq:I2_after_angle_Tmatrix}
\end{aligned}
\end{equation}
In the integrand, the $T$ matrix is evaluated at the angle between $\bk$ and $\bq$ fixed by energy conservation~\eqref{eq:x_kq}.

We now replace the vector argument $\bq$ of the $T$ matrix by the scalar arguments $(q,x)$, where $q=|\bq|$ and $x\equiv x_{kq}(\Omega)$ is the cosine of the angle between $\bk$ and $\bq$, as fixed by energy conservation~\eqref{eq:x_kq}. To isolate the kinematic contribution, we replace the $T$ matrix by its value at the upper end of the allowed interval:
\begin{equation}
T_k(q,x; E_{\bm k})
\approx
T_{p_{\rm F}}(E_k,\Omega)
\equiv
T_k\left(q=p_{\rm F},x=x_{p_{\rm F}}\right),
\label{eq:T_pF_approx}
\end{equation}
where
\begin{equation}
x_{p_{\rm F}}
=
\frac{
E_k-\Omega-\alpha_e k^2
}{
2\alpha_e kp_{\rm F}
}.
\label{eq:x_pF}
\end{equation}
This approximation retains the exact kinematics of recombination with recoil and neglects the variation of the $T$ matrix over the allowed range of $q$. The remaining integral over $q$ can then be evaluated analytically. We introduce
\begin{equation}
\mathcal X_k(\Omega)
=
\int_{q_{\min}}^{p_{\rm F}}
\frac{dq}{\sqrt{1-x^2}}
=
\sqrt{p_{\rm F}^2-q_{\rm kin}^2}
-
\sqrt{q_{\min}^2-q_{\rm kin}^2}.
\label{eq:Phi_kin}
\end{equation}
Here $q_{\min}$ and $q_{\rm kin}=q\,|x_{kq}|$ depend on $k$ and $\Omega$. Equation~\eqref{eq:Phi_kin} applies when $q_{\min}<p_{\rm F}$, and otherwise $\mathcal X_k(\Omega)=0$. Thus, in approximation~\eqref{eq:T_pF_approx}, the recoil recombination contribution reduces to a one-dimensional integral:
\begin{equation}
\begin{aligned}
I_2^{(p_{\rm F})}(\Omega)
&=
\frac{1}{8\pi^3\alpha_e \Omega^2}
\int_0^{k_{\max}} dk\,
N_k^{\rm FP}Z_k\\
&\quad\times\left|T_{p_{\rm F}}(E_k,\Omega)\right|^2
\mathcal X_k(\Omega).
\label{eq:I2_pF}
\end{aligned}
\end{equation}
The integration in Eq.~\eqref{eq:I2_pF} runs along the attractive polaron branch.

The scattering matrix in Eq.~\eqref{eq:T:pol} can be expressed in a more convenient form. At $q=p_{\rm F}$, energy conservation and $E_{\rm F}=\alpha_e p_{\rm F}^2$ give $p^2= \alpha_e^{-1}(E_k-\Omega+E_{\rm F})$. We also introduce the notation
\begin{equation}
\alpha_T=\frac{\hbar^2}{2M_T},
\qquad
\alpha_\mu=\frac{\hbar^2}{2\mu},
\end{equation}
Then, at $q=p_{\rm F}$, the quantities entering the infrared energy scale in Eq.~\eqref{eq:T:pol} take the form
\begin{equation}
\begin{aligned}
\label{infra:scales}
\mathcal E_0
&=
\alpha_Tp^2-E_k-E_{\rm F}-\mathrm i0,
\\
E_0^{\rm rel}
&=
\alpha_\mu\left(\frac{m_e}{M_T}\right)^2p^2,
\\
E_{\rm F}^{(\mathrm{rel})}
&=
\frac{m_e}{\mu}E_{\rm F}.
\end{aligned}
\end{equation}
Let $a = E_{\rm F}^{(\mathrm{rel})}+\mathcal E_0-E_0^{\rm rel}$. The infrared energy scale in Eq.~\eqref{eq:T:pol} can then be written as
\begin{equation}
\mathcal E_{p_{\rm F}}(E_k,\Omega)
=
\frac{1}{2}
\left[
a+\sqrt{a^2+4\mathcal E_0E_0^{\rm rel}}
\right].
\label{eq:Einfra_pF}
\end{equation}
The square-root branch corresponding to the retarded response is selected by analytic continuation according to the prescription $\mathcal E_0 \to \mathcal E_0 -\mathrm i0$, which ensures causality. The $T$ matrix entering the recoil recombination amplitude is thus
\begin{equation}
T_{p_{\rm F}}(E_k,\Omega)
=
\frac{1}{
\mathcal D
\ln\!\left[
E_T/\mathcal E_{p_{\rm F}}(E_k,\Omega)
\right]
}.
\label{eq:T_pF}
\end{equation}
The result calculated from Eqs.~\eqref{eq:I2_pF} and \eqref{eq:T_pF} is shown in Fig.~\ref{fig:recoil}(b) as the curve $I_2^{(p_{\rm F})}(\Omega)$. This curve qualitatively reproduces the feature near $\Omega = \Omega_{\rm crit}$, but overestimates its intensity because it neglects the $q$ dependence of the scattering matrix.

To identify the physical mechanism of this effect, we consider the strong variation of the $T$ matrix near its pole, close to the upper boundary of the allowed region. For this analysis, we replace $E_k$ by an independent argument $E$ in Eqs.~\eqref{infra:scales}--\eqref{eq:Einfra_pF} and introduce $\mathscr R=a^2+4\mathcal E_0E_0^{\rm rel}$. In calculating the spectrum, we set $E=E_k$. For each $\Omega$, the position of the pole of $T_{p_{\rm F}}$ is determined by the formal condition
\begin{equation}
\mathcal E_{p_{\rm F}}(E_*(\Omega),\Omega)=E_T.
\label{eq:Epole}
\end{equation}
We expand $\mathcal E_{p_{\rm F}}(E,\Omega)$ about the solution $E=E_*(\Omega)$. The coefficient of the term linear in $E$ is
\begin{equation}
\begin{aligned}
v_*(\Omega)
&=
\left.
\frac{\partial\mathcal E_{p_{\rm F}}(E,\Omega)}{\partial E}
\right|_{E=E_*(\Omega)}\\
&=
\left.
\left[
\frac{a_E}{2}
+
\frac{\mathscr R_E}{4\sqrt{\mathscr R}}
\right]
\right|_{E=E_*(\Omega)},
\label{eq:vstar_general}
\end{aligned}
\end{equation}
where the derivatives are evaluated at fixed $\Omega$:
\begin{equation}
a_E\equiv\frac{\partial a}{\partial E}
=
-\frac{M_X^2+m_e^2}{M_XM_T},
\qquad
\mathscr R_E\equiv\frac{\partial\mathscr R}{\partial E}.
\end{equation}
Linearizing the logarithm in Eq.~\eqref{eq:T_pF} near the pole gives
\begin{equation}
\left|T_{p_{\rm F}}(E,\Omega)\right|^2
\simeq
\frac{E_T^2}{\mathcal D^2|v_*(\Omega)|^2}
\frac{1}{[E-E_*(\Omega)]^2}.
\end{equation}
In a real system, homogeneous and inhomogeneous broadening regularize this divergence.
The vanishing of the denominator formally determines the position of the $T$-matrix pole on the energy-conserving surface for recombination with recoil. The equation
\begin{equation}
E_*(\Omega)=E_k
\label{eq:Omega*}
\end{equation}
determines the dependence $\Omega_*(k)$ shown in the upper panels of Fig.~\ref{fig:boundaries}. For an optical transition to satisfy this condition, the kinematic and Pauli constraints must also be met.

We introduce the characteristic energy $\Omega_{\rm cross}$ at which the formal pole position coincides with the energy at the endpoint of the polaron branch:
\begin{equation}
E_*(\Omega_{\rm cross})=E_{k_{\max}},
\qquad
\mathcal E_{p_{\rm F}}(E_{k_{\max}},\Omega_{\rm cross})=E_T.
\label{eq:Omega_cross}
\end{equation}
Near this energy, we can write
\begin{equation}
\begin{aligned}
E_*(\Omega)
&\simeq
E_{k_{\max}}
-C_1(\Omega-\Omega_{\rm cross}),
\\
C_1&=
-\left.
\frac{dE_*}{d\Omega}
\right|_{\Omega=\Omega_{\rm cross}}>0.
\end{aligned}
\end{equation}
Setting $E=E_k$ and replacing the slowly varying factor $v_*(\Omega)$ by its value at $\Omega_{\rm cross}$, we obtain
\begin{equation}
\begin{aligned}
\left|T_{p_{\rm F}}(E_k,\Omega)\right|^2
&\simeq
\frac{E_T^2}
{\mathcal D^2|v_*(\Omega_{\rm cross})|^2}\\
&\quad\times\frac{1}{
\left[
E_k-E_{k_{\max}}
+C_1(\Omega-\Omega_{\rm cross})
\right]^2}.
\label{eq:Tpole}
\end{aligned}
\end{equation}
For example, at $E_{\rm F}=10$~meV, $\Omega_{\rm cross}$ is close to $\Omega_{\rm crit,2}$. The pole is approached near the energy at which the upper limit of integration over $k$ changes (Fig.~\ref{fig:boundaries}). Figure~\ref{fig:boundaries}(c) shows the three characteristic energies as functions of $E_{\rm F}$. The upper critical energy $\Omega_{\rm crit}$ increases monotonically, whereas $\Omega_{\rm crit,2}$ and $\Omega_{\rm cross}$ vary nonmonotonically at low Fermi energies. For $E_{\rm F}\gtrsim7$~meV, the latter two curves nearly coincide. The difference $\Omega_{\rm crit}-\Omega_{\rm crit,2}$ gives the width of the energy interval in which both bounds of the allowed wave-vector range are given by the roots $k_\pm(\Omega)$.

For $\Omega<\Omega_{\rm cross}$, we have $E_*(\Omega)>E_{k_{\max}}$, so the pole of $T_{p_{\rm F}}$ lies above the energy at the endpoint of the polaron branch. The calculations in Fig.~\ref{fig:boundaries} show that the line $\Omega_*(k)$ lies above the upper kinematic boundary $\Omega_{\rm upper}(k)$~\eqref{eq:Omega_upper} in the parameter range considered. The pole therefore lies outside the region of allowed transitions.

The enhancement near $\Omega_{\rm crit,2}$ arises as the allowed region approaches the pole near the endpoint of the polaron branch. As $\Omega$ decreases further below $\Omega_{\rm cross}$, the magnitude of $C_1(\Omega-\Omega_{\rm cross})$ grows. As $E_k\to E_{k_{\max}}$, the magnitude of the denominator in Eq.~\eqref{eq:Tpole} increases, and the enhancement weakens.

In the right panel of Fig.~\ref{fig:recoil}, the numerical spectrum at $E_{\rm F}=10$~meV is compared with the approximations $I_2^{(p_{\rm F})}$ and $I_{2,\rm pole}^{(p_{\rm F})}$, which use Eqs.~\eqref{eq:T_pF} and \eqref{eq:Tpole}, respectively. The rough approximation~\eqref{eq:Tpole} differs little from the more accurate expression~\eqref{eq:T_pF} near the upper spectral boundary. Overall, setting $q=p_{\rm F}$ reproduces the low- and high-energy structure, but overestimates the intensity. Together with the pole analysis, this points to resonant enhancement of the matrix element near the upper edge of the emission spectrum, while the positions of the features are determined by the kinematic conditions.

%\FloatBarrier
\section{Conclusion}

In this work, we investigated the luminescence spectra of two-dimensional Suris tetrons within the variational approximation. The spectrum contains two physically distinct contributions: direct recombination of the exciton component and recombination with recoil, which leaves an electron--hole excitation in the Fermi sea.

Kinematic analysis based on energy and momentum conservation established the lower and upper boundaries of the recoil recombination spectrum and identified the characteristic energies $\Omega_{\rm crit}$ and $\Omega_{\rm crit,2}$, between which emission is enhanced. The high-energy feature arises as the region of allowed transitions approaches the pole of the electron--exciton scattering matrix near the endpoint of the attractive polaron branch. The recoil kinematics primarily determine the position of the feature, while its intensity depends strongly on the energy and momentum dependence of the matrix element.

The results show that the luminescence lineshape cannot be reduced to the absorption spectral function. Recoil processes provide additional information about the correlation of the Suris tetron with a hole in the Fermi sea. Quantitative comparison with experiment requires accounting for the finite broadening of the pole contribution, the actual momentum distribution of the polarons, and possible overlap with emission from the trion--hole continuum.

\section*{Acknowledgments}
The authors thank A. Imamoglu, L. Lombez, X. Marie, P. Renucci, and R. Schmidt for valuable discussions.

\section*{Funding}
This work was supported by Russian Science Foundation grant 23-12-00142-Continuation.

\section*{Conflict of Interest}
The authors declare that they have no conflict of interest.

% TRANSLATION NOTE: The two Russian-language entries [7] and [17] are printed
% from the original Zotero data. Confirm whether the English-language edition
% should cite their translated journal versions.
%\bibliographystyle{apsrev4-2}
%\bibliography{PolaronsTetrons}

\begin{thebibliography}{41}%
\makeatletter
\providecommand \@ifxundefined [1]{%
 \@ifx{#1\undefined}
}%
\providecommand \@ifnum [1]{%
 \ifnum #1\expandafter \@firstoftwo
 \else \expandafter \@secondoftwo
 \fi
}%
\providecommand \@ifx [1]{%
 \ifx #1\expandafter \@firstoftwo
 \else \expandafter \@secondoftwo
 \fi
}%
\providecommand \natexlab [1]{#1}%
\providecommand \enquote  [1]{``#1''}%
\providecommand \bibnamefont  [1]{#1}%
\providecommand \bibfnamefont [1]{#1}%
\providecommand \citenamefont [1]{#1}%
\providecommand \href@noop [0]{\@secondoftwo}%
\providecommand \href [0]{\begingroup \@sanitize@url \@href}%
\providecommand \@href[1]{\@@startlink{#1}\@@href}%
\providecommand \@@href[1]{\endgroup#1\@@endlink}%
\providecommand \@sanitize@url [0]{\catcode `\\12\catcode `\$12\catcode
  `\&12\catcode `\#12\catcode `\^12\catcode `\_12\catcode `\%12\relax}%
\providecommand \@@startlink[1]{}%
\providecommand \@@endlink[0]{}%
\providecommand \url  [0]{\begingroup\@sanitize@url \@url }%
\providecommand \@url [1]{\endgroup\@href {#1}{\urlprefix }}%
\providecommand \urlprefix  [0]{URL }%
\providecommand \Eprint [0]{\href }%
\providecommand \doibase [0]{https://doi.org/}%
\providecommand \selectlanguage [0]{\@gobble}%
\providecommand \bibinfo  [0]{\@secondoftwo}%
\providecommand \bibfield  [0]{\@secondoftwo}%
\providecommand \translation [1]{[#1]}%
\providecommand \BibitemOpen [0]{}%
\providecommand \bibitemStop [0]{}%
\providecommand \bibitemNoStop [0]{.\EOS\space}%
\providecommand \EOS [0]{\spacefactor3000\relax}%
\providecommand \BibitemShut  [1]{\csname bibitem#1\endcsname}%
\let\auto@bib@innerbib\@empty
%</preamble>
\bibitem [{\citenamefont {Suris}\ \emph {et~al.}(2001)\citenamefont {Suris},
  \citenamefont {Kochereshko}, \citenamefont {Astakhov}, \citenamefont
  {Yakovlev}, \citenamefont {Ossau}, \citenamefont {Nürnberger}, \citenamefont
  {Faschinger}, \citenamefont {Landwehr}, \citenamefont {Wojtowicz},
  \citenamefont {Karczewski},\ and\ \citenamefont
  {Kossut}}]{surisExcitonsTrionsModified2001}%
  \BibitemOpen
  \bibfield  {author} {\bibinfo {author} {\bibfnamefont {R.}~\bibnamefont
  {Suris}}, \bibinfo {author} {\bibfnamefont {V.}~\bibnamefont {Kochereshko}},
  \bibinfo {author} {\bibfnamefont {G.}~\bibnamefont {Astakhov}}, \bibinfo
  {author} {\bibfnamefont {D.}~\bibnamefont {Yakovlev}}, \bibinfo {author}
  {\bibfnamefont {W.}~\bibnamefont {Ossau}}, \bibinfo {author} {\bibfnamefont
  {J.}~\bibnamefont {Nürnberger}}, \bibinfo {author} {\bibfnamefont
  {W.}~\bibnamefont {Faschinger}}, \bibinfo {author} {\bibfnamefont
  {G.}~\bibnamefont {Landwehr}}, \bibinfo {author} {\bibfnamefont
  {T.}~\bibnamefont {Wojtowicz}}, \bibinfo {author} {\bibfnamefont
  {G.}~\bibnamefont {Karczewski}},\ and\ \bibinfo {author} {\bibfnamefont
  {J.}~\bibnamefont {Kossut}},\ }\href
  {https://doi.org/10.1002/1521-3951(200110)227:2<343::AID-PSSB343>3.0.CO;2-W}
  {\bibfield  {journal} {\bibinfo  {journal} {physica status solidi (b)}\
  }\textbf {\bibinfo {volume} {227}},\ \bibinfo {pages} {343} (\bibinfo {year}
  {2001})}\BibitemShut {NoStop}%
\bibitem [{\citenamefont {Suris}(2003)}]{ossauOpticalProperties2D2003}%
  \BibitemOpen
  \bibfield  {author} {\bibinfo {author} {\bibfnamefont {R.}~\bibnamefont
  {Suris}},\ }in\ \href@noop {} {\emph {\bibinfo {booktitle} {Optical
  {{Properties}} of {{2D Systems}} with {{Interacting Electrons}}}}},\ \bibinfo
  {editor} {edited by\ \bibinfo {editor} {\bibfnamefont {W.}~\bibnamefont
  {Ossau}}\ and\ \bibinfo {editor} {\bibfnamefont {R.}~\bibnamefont {Suris}}}\
  (\bibinfo  {publisher} {NATO ASI},\ \bibinfo {year} {2003})\ Chap.\ \bibinfo
  {chapter} {R. A. Suris,}\BibitemShut {NoStop}%
\bibitem [{\citenamefont {Suris}(2013)}]{surisCorrelationTrionHole2013}%
  \BibitemOpen
  \bibfield  {author} {\bibinfo {author} {\bibfnamefont {R.~A.}\ \bibnamefont
  {Suris}},\ }\bibfield  {journal} {\bibinfo  {journal} {preprint
  arXiv.1310.6120}\ }\href {https://doi.org/10.48550/arXiv.1310.6120}
  {10.48550/arXiv.1310.6120} (\bibinfo {year} {2013}),\ \Eprint
  {https://arxiv.org/abs/1310.6120} {arXiv:1310.6120 [cond-mat.mes-hall]}
  \BibitemShut {NoStop}%
\bibitem [{\citenamefont {Kheng}\ \emph {et~al.}(1993)\citenamefont {Kheng},
  \citenamefont {Cox}, \citenamefont {{d' Aubigné}}, \citenamefont {Bassani},
  \citenamefont {Saminadayar},\ and\ \citenamefont
  {Tatarenko}}]{khengObservationNegativelyCharged1993}%
  \BibitemOpen
  \bibfield  {author} {\bibinfo {author} {\bibfnamefont {K.}~\bibnamefont
  {Kheng}}, \bibinfo {author} {\bibfnamefont {R.~T.}\ \bibnamefont {Cox}},
  \bibinfo {author} {\bibfnamefont {M.~Y.}\ \bibnamefont {{d' Aubigné}}},
  \bibinfo {author} {\bibfnamefont {F.}~\bibnamefont {Bassani}}, \bibinfo
  {author} {\bibfnamefont {K.}~\bibnamefont {Saminadayar}},\ and\ \bibinfo
  {author} {\bibfnamefont {S.}~\bibnamefont {Tatarenko}},\ }\href
  {https://doi.org/10.1103/PhysRevLett.71.1752} {\bibfield  {journal} {\bibinfo
   {journal} {Phys. Rev. Lett.}\ }\textbf {\bibinfo {volume} {71}},\ \bibinfo
  {pages} {1752} (\bibinfo {year} {1993})}\BibitemShut {NoStop}%
\bibitem [{\citenamefont {Finkelstein}\ \emph {et~al.}(1995)\citenamefont
  {Finkelstein}, \citenamefont {Shtrikman},\ and\ \citenamefont
  {{Bar-Joseph}}}]{finkelsteinOpticalSpectroscopyTwoDimensional1995}%
  \BibitemOpen
  \bibfield  {author} {\bibinfo {author} {\bibfnamefont {G.}~\bibnamefont
  {Finkelstein}}, \bibinfo {author} {\bibfnamefont {H.}~\bibnamefont
  {Shtrikman}},\ and\ \bibinfo {author} {\bibfnamefont {I.}~\bibnamefont
  {{Bar-Joseph}}},\ }\href {https://doi.org/10.1103/PhysRevLett.74.976}
  {\bibfield  {journal} {\bibinfo  {journal} {Phys. Rev. Lett.}\ }\textbf
  {\bibinfo {volume} {74}},\ \bibinfo {pages} {976} (\bibinfo {year}
  {1995})}\BibitemShut {NoStop}%
\bibitem [{\citenamefont {Astakhov}\ \emph {et~al.}(2000)\citenamefont
  {Astakhov}, \citenamefont {Kochereshko}, \citenamefont {Yakovlev},
  \citenamefont {Ossau}, \citenamefont {Nurnberger}, \citenamefont
  {Faschinger},\ and\ \citenamefont
  {Landwehr}}]{astakhovOscillatorStrengthTrion2000}%
  \BibitemOpen
  \bibfield  {author} {\bibinfo {author} {\bibfnamefont {G.~V.}\ \bibnamefont
  {Astakhov}}, \bibinfo {author} {\bibfnamefont {V.~P.}\ \bibnamefont
  {Kochereshko}}, \bibinfo {author} {\bibfnamefont {D.~R.}\ \bibnamefont
  {Yakovlev}}, \bibinfo {author} {\bibfnamefont {W.}~\bibnamefont {Ossau}},
  \bibinfo {author} {\bibfnamefont {J.}~\bibnamefont {Nurnberger}}, \bibinfo
  {author} {\bibfnamefont {W.}~\bibnamefont {Faschinger}},\ and\ \bibinfo
  {author} {\bibfnamefont {G.}~\bibnamefont {Landwehr}},\ }\href@noop {}
  {\bibfield  {journal} {\bibinfo  {journal} {Phys. Rev. B}\ }\textbf {\bibinfo
  {volume} {62}},\ \bibinfo {pages} {10345} (\bibinfo {year}
  {2000})}\BibitemShut {NoStop}%
\bibitem [{\citenamefont {Semina}\ and\ \citenamefont
  {Suris}(2022)}]{seminaLocalizedExcitonsTrions2022}%
  \BibitemOpen
  \bibfield  {author} {\bibinfo {author} {\bibfnamefont {M.~A.}\ \bibnamefont
  {Semina}}\ and\ \bibinfo {author} {\bibfnamefont {R.~A.}\ \bibnamefont
  {Suris}},\ }\href {https://doi.org/10.3367/ufne.2020.11.038867} {\bibfield
  {journal} {\bibinfo  {journal} {Physics-Uspekhi}\ }\textbf {\bibinfo {volume}
  {65}},\ \bibinfo {pages} {111} (\bibinfo {year} {2022})}\BibitemShut
  {NoStop}%
\bibitem [{\citenamefont {Zhukov}\ \emph {et~al.}(2007)\citenamefont {Zhukov},
  \citenamefont {Yakovlev}, \citenamefont {Bayer}, \citenamefont {Glazov},
  \citenamefont {Ivchenko}, \citenamefont {Karczewski}, \citenamefont
  {Wojtowicz},\ and\ \citenamefont {Kossut}}]{ivchenko237}%
  \BibitemOpen
  \bibfield  {author} {\bibinfo {author} {\bibfnamefont {E.}~\bibnamefont
  {Zhukov}}, \bibinfo {author} {\bibfnamefont {D.}~\bibnamefont {Yakovlev}},
  \bibinfo {author} {\bibfnamefont {M.}~\bibnamefont {Bayer}}, \bibinfo
  {author} {\bibfnamefont {M.}~\bibnamefont {Glazov}}, \bibinfo {author}
  {\bibfnamefont {E.}~\bibnamefont {Ivchenko}}, \bibinfo {author}
  {\bibfnamefont {G.}~\bibnamefont {Karczewski}}, \bibinfo {author}
  {\bibfnamefont {T.}~\bibnamefont {Wojtowicz}},\ and\ \bibinfo {author}
  {\bibfnamefont {J.}~\bibnamefont {Kossut}},\ }\href@noop {} {\bibfield
  {journal} {\bibinfo  {journal} {Physical Review B}\ }\textbf {\bibinfo
  {volume} {76}},\ \bibinfo {pages} {205310} (\bibinfo {year}
  {2007})}\BibitemShut {NoStop}%
\bibitem [{\citenamefont {Rapaport}\ \emph {et~al.}(2001)\citenamefont
  {Rapaport}, \citenamefont {Cohen}, \citenamefont {Ron}, \citenamefont
  {Linder},\ and\ \citenamefont
  {Pfeiffer}}]{rapaportNegativelyChargedPolaritons2001}%
  \BibitemOpen
  \bibfield  {author} {\bibinfo {author} {\bibfnamefont {R.}~\bibnamefont
  {Rapaport}}, \bibinfo {author} {\bibfnamefont {E.}~\bibnamefont {Cohen}},
  \bibinfo {author} {\bibfnamefont {A.}~\bibnamefont {Ron}}, \bibinfo {author}
  {\bibfnamefont {E.}~\bibnamefont {Linder}},\ and\ \bibinfo {author}
  {\bibfnamefont {L.~N.}\ \bibnamefont {Pfeiffer}},\ }\href
  {https://doi.org/10.1103/PhysRevB.63.235310} {\bibfield  {journal} {\bibinfo
  {journal} {Phys. Rev. B}\ }\textbf {\bibinfo {volume} {63}},\ \bibinfo
  {pages} {235310} (\bibinfo {year} {2001})}\BibitemShut {NoStop}%
\bibitem [{\citenamefont {Koudinov}\ \emph {et~al.}(2014)\citenamefont
  {Koudinov}, \citenamefont {Kehl}, \citenamefont {Rodina}, \citenamefont
  {Geurts}, \citenamefont {Wolverson},\ and\ \citenamefont
  {Karczewski}}]{koudinovSurisTetronsPossible2014}%
  \BibitemOpen
  \bibfield  {author} {\bibinfo {author} {\bibfnamefont {A.~V.}\ \bibnamefont
  {Koudinov}}, \bibinfo {author} {\bibfnamefont {C.}~\bibnamefont {Kehl}},
  \bibinfo {author} {\bibfnamefont {A.~V.}\ \bibnamefont {Rodina}}, \bibinfo
  {author} {\bibfnamefont {J.}~\bibnamefont {Geurts}}, \bibinfo {author}
  {\bibfnamefont {D.}~\bibnamefont {Wolverson}},\ and\ \bibinfo {author}
  {\bibfnamefont {G.}~\bibnamefont {Karczewski}},\ }\href
  {https://doi.org/10.1103/PhysRevLett.112.147402} {\bibfield  {journal}
  {\bibinfo  {journal} {Phys. Rev. Lett.}\ }\textbf {\bibinfo {volume} {112}},\
  \bibinfo {pages} {147402} (\bibinfo {year} {2014})}\BibitemShut {NoStop}%
\bibitem [{\citenamefont {Zwierlein}\ \emph {et~al.}(2006)\citenamefont
  {Zwierlein}, \citenamefont {Schunck}, \citenamefont {Schirotzek},\ and\
  \citenamefont {Ketterle}}]{zwierleinDirectObservationSuperfluid2006}%
  \BibitemOpen
  \bibfield  {author} {\bibinfo {author} {\bibfnamefont {M.~W.}\ \bibnamefont
  {Zwierlein}}, \bibinfo {author} {\bibfnamefont {C.~H.}\ \bibnamefont
  {Schunck}}, \bibinfo {author} {\bibfnamefont {A.}~\bibnamefont
  {Schirotzek}},\ and\ \bibinfo {author} {\bibfnamefont {W.}~\bibnamefont
  {Ketterle}},\ }\href {https://doi.org/10.1038/nature04936} {\bibfield
  {journal} {\bibinfo  {journal} {Nature}\ }\textbf {\bibinfo {volume} {442}},\
  \bibinfo {pages} {54} (\bibinfo {year} {2006})}\BibitemShut {NoStop}%
\bibitem [{\citenamefont {Massignan}\ \emph {et~al.}(2026)\citenamefont
  {Massignan}, \citenamefont {Schmidt}, \citenamefont {Astrakharchik},
  \citenamefont {İmamoglu}, \citenamefont {Zwierlein}, \citenamefont {Arlt},\
  and\ \citenamefont {Bruun}}]{massignanPolaronsAtomicGases2026}%
  \BibitemOpen
  \bibfield  {author} {\bibinfo {author} {\bibfnamefont {P.}~\bibnamefont
  {Massignan}}, \bibinfo {author} {\bibfnamefont {R.}~\bibnamefont {Schmidt}},
  \bibinfo {author} {\bibfnamefont {G.~E.}\ \bibnamefont {Astrakharchik}},
  \bibinfo {author} {\bibfnamefont {A.}~\bibnamefont {İmamoglu}}, \bibinfo
  {author} {\bibfnamefont {M.}~\bibnamefont {Zwierlein}}, \bibinfo {author}
  {\bibfnamefont {J.~J.}\ \bibnamefont {Arlt}},\ and\ \bibinfo {author}
  {\bibfnamefont {G.~M.}\ \bibnamefont {Bruun}},\ }\href
  {https://doi.org/10.1103/4nng-bb9z} {\bibfield  {journal} {\bibinfo
  {journal} {Reviews of Modern Physics}\ }\textbf {\bibinfo {volume} {98}},\
  \bibinfo {pages} {035002} (\bibinfo {year} {2026})}\BibitemShut {NoStop}%
\bibitem [{\citenamefont {Chevy}(2006)}]{chevyUniversalPhaseDiagram2006}%
  \BibitemOpen
  \bibfield  {author} {\bibinfo {author} {\bibfnamefont {F.}~\bibnamefont
  {Chevy}},\ }\href {https://doi.org/10.1103/PhysRevA.74.063628} {\bibfield
  {journal} {\bibinfo  {journal} {Phys. Rev. A}\ }\textbf {\bibinfo {volume}
  {74}},\ \bibinfo {pages} {063628} (\bibinfo {year} {2006})}\BibitemShut
  {NoStop}%
\bibitem [{\citenamefont {Klawunn}\ and\ \citenamefont
  {Recati}(2011)}]{klawunnFermiPolaronTwo2011}%
  \BibitemOpen
  \bibfield  {author} {\bibinfo {author} {\bibfnamefont {M.}~\bibnamefont
  {Klawunn}}\ and\ \bibinfo {author} {\bibfnamefont {A.}~\bibnamefont
  {Recati}},\ }\href {https://doi.org/10.1103/PhysRevA.84.033607} {\bibfield
  {journal} {\bibinfo  {journal} {Phys. Rev. A}\ }\textbf {\bibinfo {volume}
  {84}},\ \bibinfo {pages} {033607} (\bibinfo {year} {2011})}\BibitemShut
  {NoStop}%
\bibitem [{\citenamefont {Schmidt}\ \emph {et~al.}(2012)\citenamefont
  {Schmidt}, \citenamefont {Enss}, \citenamefont {Pietilä},\ and\
  \citenamefont {Demler}}]{schmidtFermiPolaronsTwo2012}%
  \BibitemOpen
  \bibfield  {author} {\bibinfo {author} {\bibfnamefont {R.}~\bibnamefont
  {Schmidt}}, \bibinfo {author} {\bibfnamefont {T.}~\bibnamefont {Enss}},
  \bibinfo {author} {\bibfnamefont {V.}~\bibnamefont {Pietilä}},\ and\
  \bibinfo {author} {\bibfnamefont {E.}~\bibnamefont {Demler}},\ }\href
  {https://doi.org/10.1103/PhysRevA.85.021602} {\bibfield  {journal} {\bibinfo
  {journal} {Phys. Rev. A}\ }\textbf {\bibinfo {volume} {85}},\ \bibinfo
  {pages} {021602} (\bibinfo {year} {2012})}\BibitemShut {NoStop}%
\bibitem [{\citenamefont {Wang}\ \emph {et~al.}(2018)\citenamefont {Wang},
  \citenamefont {Chernikov}, \citenamefont {Glazov}, \citenamefont {Heinz},
  \citenamefont {Marie}, \citenamefont {Amand},\ and\ \citenamefont
  {Urbaszek}}]{wangColloquiumExcitonsAtomically2018}%
  \BibitemOpen
  \bibfield  {author} {\bibinfo {author} {\bibfnamefont {G.}~\bibnamefont
  {Wang}}, \bibinfo {author} {\bibfnamefont {A.}~\bibnamefont {Chernikov}},
  \bibinfo {author} {\bibfnamefont {M.~M.}\ \bibnamefont {Glazov}}, \bibinfo
  {author} {\bibfnamefont {T.~F.}\ \bibnamefont {Heinz}}, \bibinfo {author}
  {\bibfnamefont {X.}~\bibnamefont {Marie}}, \bibinfo {author} {\bibfnamefont
  {T.}~\bibnamefont {Amand}},\ and\ \bibinfo {author} {\bibfnamefont
  {B.}~\bibnamefont {Urbaszek}},\ }\href
  {https://doi.org/10.1103/RevModPhys.90.021001} {\bibfield  {journal}
  {\bibinfo  {journal} {Rev. Mod. Phys.}\ }\textbf {\bibinfo {volume} {90}},\
  \bibinfo {pages} {021001} (\bibinfo {year} {2018})}\BibitemShut {NoStop}%
\bibitem [{\citenamefont {Durnev}\ and\ \citenamefont
  {Glazov}(2018)}]{durnevExcitonsTrionsTwodimensional2018}%
  \BibitemOpen
  \bibfield  {author} {\bibinfo {author} {\bibfnamefont {M.~V.}\ \bibnamefont
  {Durnev}}\ and\ \bibinfo {author} {\bibfnamefont {M.~M.}\ \bibnamefont
  {Glazov}},\ }\href {https://doi.org/10.3367/ufne.2017.07.038172} {\bibfield
  {journal} {\bibinfo  {journal} {Physics-Uspekhi}\ }\textbf {\bibinfo {volume}
  {61}},\ \bibinfo {pages} {825} (\bibinfo {year} {2018})}\BibitemShut
  {NoStop}%
\bibitem [{\citenamefont {Mak}\ \emph {et~al.}(2013)\citenamefont {Mak},
  \citenamefont {He}, \citenamefont {Lee}, \citenamefont {Lee}, \citenamefont
  {Hone}, \citenamefont {Heinz},\ and\ \citenamefont
  {Shan}}]{makTightlyBoundTrions2013}%
  \BibitemOpen
  \bibfield  {author} {\bibinfo {author} {\bibfnamefont {K.~F.}\ \bibnamefont
  {Mak}}, \bibinfo {author} {\bibfnamefont {K.}~\bibnamefont {He}}, \bibinfo
  {author} {\bibfnamefont {C.}~\bibnamefont {Lee}}, \bibinfo {author}
  {\bibfnamefont {G.~H.}\ \bibnamefont {Lee}}, \bibinfo {author} {\bibfnamefont
  {J.}~\bibnamefont {Hone}}, \bibinfo {author} {\bibfnamefont {T.~F.}\
  \bibnamefont {Heinz}},\ and\ \bibinfo {author} {\bibfnamefont
  {J.}~\bibnamefont {Shan}},\ }\href {http://dx.doi.org/10.1038/nmat3505}
  {\bibfield  {journal} {\bibinfo  {journal} {Nat Mater}\ }\textbf {\bibinfo
  {volume} {12}},\ \bibinfo {pages} {207} (\bibinfo {year} {2013})}\BibitemShut
  {NoStop}%
\bibitem [{\citenamefont {Courtade}\ \emph {et~al.}(2017)\citenamefont
  {Courtade}, \citenamefont {Semina}, \citenamefont {Manca}, \citenamefont
  {Glazov}, \citenamefont {Robert}, \citenamefont {Cadiz}, \citenamefont
  {Wang}, \citenamefont {Taniguchi}, \citenamefont {Watanabe}, \citenamefont
  {Pierre}, \citenamefont {Escoffier}, \citenamefont {Ivchenko}, \citenamefont
  {Renucci}, \citenamefont {Marie}, \citenamefont {Amand},\ and\ \citenamefont
  {Urbaszek}}]{ivchenko314}%
  \BibitemOpen
  \bibfield  {author} {\bibinfo {author} {\bibfnamefont {E.}~\bibnamefont
  {Courtade}}, \bibinfo {author} {\bibfnamefont {M.}~\bibnamefont {Semina}},
  \bibinfo {author} {\bibfnamefont {M.}~\bibnamefont {Manca}}, \bibinfo
  {author} {\bibfnamefont {M.}~\bibnamefont {Glazov}}, \bibinfo {author}
  {\bibfnamefont {C.}~\bibnamefont {Robert}}, \bibinfo {author} {\bibfnamefont
  {F.}~\bibnamefont {Cadiz}}, \bibinfo {author} {\bibfnamefont
  {G.}~\bibnamefont {Wang}}, \bibinfo {author} {\bibfnamefont {T.}~\bibnamefont
  {Taniguchi}}, \bibinfo {author} {\bibfnamefont {K.}~\bibnamefont {Watanabe}},
  \bibinfo {author} {\bibfnamefont {M.}~\bibnamefont {Pierre}}, \bibinfo
  {author} {\bibfnamefont {W.}~\bibnamefont {Escoffier}}, \bibinfo {author}
  {\bibfnamefont {E.}~\bibnamefont {Ivchenko}}, \bibinfo {author}
  {\bibfnamefont {P.}~\bibnamefont {Renucci}}, \bibinfo {author} {\bibfnamefont
  {X.}~\bibnamefont {Marie}}, \bibinfo {author} {\bibfnamefont
  {T.}~\bibnamefont {Amand}},\ and\ \bibinfo {author} {\bibfnamefont
  {B.}~\bibnamefont {Urbaszek}},\ }\href@noop {} {\bibfield  {journal}
  {\bibinfo  {journal} {Physical Review B}\ }\textbf {\bibinfo {volume} {96}},\
  \bibinfo {pages} {085302} (\bibinfo {year} {2017})}\BibitemShut {NoStop}%
\bibitem [{\citenamefont {Wagner}\ \emph {et~al.}(2020)\citenamefont {Wagner},
  \citenamefont {Wietek}, \citenamefont {Ziegler}, \citenamefont {Semina},
  \citenamefont {Taniguchi}, \citenamefont {Watanabe}, \citenamefont {Zipfel},
  \citenamefont {Glazov},\ and\ \citenamefont
  {Chernikov}}]{wagnerAutoionizationDressingExcited2020}%
  \BibitemOpen
  \bibfield  {author} {\bibinfo {author} {\bibfnamefont {K.}~\bibnamefont
  {Wagner}}, \bibinfo {author} {\bibfnamefont {E.}~\bibnamefont {Wietek}},
  \bibinfo {author} {\bibfnamefont {J.~D.}\ \bibnamefont {Ziegler}}, \bibinfo
  {author} {\bibfnamefont {M.~A.}\ \bibnamefont {Semina}}, \bibinfo {author}
  {\bibfnamefont {T.}~\bibnamefont {Taniguchi}}, \bibinfo {author}
  {\bibfnamefont {K.}~\bibnamefont {Watanabe}}, \bibinfo {author}
  {\bibfnamefont {J.}~\bibnamefont {Zipfel}}, \bibinfo {author} {\bibfnamefont
  {M.~M.}\ \bibnamefont {Glazov}},\ and\ \bibinfo {author} {\bibfnamefont
  {A.}~\bibnamefont {Chernikov}},\ }\href
  {https://doi.org/10.1103/PhysRevLett.125.267401} {\bibfield  {journal}
  {\bibinfo  {journal} {Phys. Rev. Lett.}\ }\textbf {\bibinfo {volume} {125}},\
  \bibinfo {pages} {267401} (\bibinfo {year} {2020})}\BibitemShut {NoStop}%
\bibitem [{\citenamefont {Sidler}\ \emph {et~al.}(line)\citenamefont {Sidler},
  \citenamefont {Back}, \citenamefont {Cotlet}, \citenamefont {Srivastava},
  \citenamefont {Fink}, \citenamefont {Kroner}, \citenamefont {Demler},\ and\
  \citenamefont {Imamoglu}}]{sidlerFermiPolaronpolaritonsChargetunable2016}%
  \BibitemOpen
  \bibfield  {author} {\bibinfo {author} {\bibfnamefont {M.}~\bibnamefont
  {Sidler}}, \bibinfo {author} {\bibfnamefont {P.}~\bibnamefont {Back}},
  \bibinfo {author} {\bibfnamefont {O.}~\bibnamefont {Cotlet}}, \bibinfo
  {author} {\bibfnamefont {A.}~\bibnamefont {Srivastava}}, \bibinfo {author}
  {\bibfnamefont {T.}~\bibnamefont {Fink}}, \bibinfo {author} {\bibfnamefont
  {M.}~\bibnamefont {Kroner}}, \bibinfo {author} {\bibfnamefont
  {E.}~\bibnamefont {Demler}},\ and\ \bibinfo {author} {\bibfnamefont
  {A.}~\bibnamefont {Imamoglu}},\ }\href {http://dx.doi.org/10.1038/nphys3949}
  {\bibfield  {journal} {\bibinfo  {journal} {Nature Physics}\ }\textbf
  {\bibinfo {volume} {13}},\ \bibinfo {pages} {255} (\bibinfo {year}
  {2016/10/31/online})}\BibitemShut {NoStop}%
\bibitem [{\citenamefont {Efimkin}\ and\ \citenamefont
  {MacDonald}(2017)}]{efimkinManybodyTheoryTrion2017}%
  \BibitemOpen
  \bibfield  {author} {\bibinfo {author} {\bibfnamefont {D.~K.}\ \bibnamefont
  {Efimkin}}\ and\ \bibinfo {author} {\bibfnamefont {A.~H.}\ \bibnamefont
  {MacDonald}},\ }\href {https://doi.org/10.1103/PhysRevB.95.035417} {\bibfield
   {journal} {\bibinfo  {journal} {Phys. Rev. B}\ }\textbf {\bibinfo {volume}
  {95}},\ \bibinfo {pages} {035417} (\bibinfo {year} {2017})}\BibitemShut
  {NoStop}%
\bibitem [{\citenamefont {Chang}\ \emph {et~al.}(2018)\citenamefont {Chang},
  \citenamefont {Shiau},\ and\ \citenamefont
  {Combescot}}]{changCrossoverTrionholeComplex2018}%
  \BibitemOpen
  \bibfield  {author} {\bibinfo {author} {\bibfnamefont {Y.-C.}\ \bibnamefont
  {Chang}}, \bibinfo {author} {\bibfnamefont {S.-Y.}\ \bibnamefont {Shiau}},\
  and\ \bibinfo {author} {\bibfnamefont {M.}~\bibnamefont {Combescot}},\ }\href
  {https://doi.org/10.1103/PhysRevB.98.235203} {\bibfield  {journal} {\bibinfo
  {journal} {Phys. Rev. B}\ }\textbf {\bibinfo {volume} {98}},\ \bibinfo
  {pages} {235203} (\bibinfo {year} {2018})}\BibitemShut {NoStop}%
\bibitem [{\citenamefont {Rana}\ \emph {et~al.}(2020)\citenamefont {Rana},
  \citenamefont {Koksal},\ and\ \citenamefont
  {Manolatou}}]{ranaManybodyTheoryOptical2020}%
  \BibitemOpen
  \bibfield  {author} {\bibinfo {author} {\bibfnamefont {F.}~\bibnamefont
  {Rana}}, \bibinfo {author} {\bibfnamefont {O.}~\bibnamefont {Koksal}},\ and\
  \bibinfo {author} {\bibfnamefont {C.}~\bibnamefont {Manolatou}},\ }\href
  {https://doi.org/10.1103/PhysRevB.102.085304} {\bibfield  {journal} {\bibinfo
   {journal} {Phys. Rev. B}\ }\textbf {\bibinfo {volume} {102}},\ \bibinfo
  {pages} {085304} (\bibinfo {year} {2020})}\BibitemShut {NoStop}%
\bibitem [{\citenamefont {Glazov}(2020)}]{glazovOpticalPropertiesCharged2020}%
  \BibitemOpen
  \bibfield  {author} {\bibinfo {author} {\bibfnamefont {M.~M.}\ \bibnamefont
  {Glazov}},\ }\href {https://doi.org/10.1063/5.0012475} {\bibfield  {journal}
  {\bibinfo  {journal} {J. Chem. Phys.}\ }\textbf {\bibinfo {volume} {153}},\
  \bibinfo {pages} {034703} (\bibinfo {year} {2020})}\BibitemShut {NoStop}%
\bibitem [{\citenamefont {Iakovlev}\ and\ \citenamefont
  {Glazov}(2023)}]{iakovlevFermiPolaronFine2023}%
  \BibitemOpen
  \bibfield  {author} {\bibinfo {author} {\bibfnamefont {Z.~A.}\ \bibnamefont
  {Iakovlev}}\ and\ \bibinfo {author} {\bibfnamefont {M.~M.}\ \bibnamefont
  {Glazov}},\ }\href {https://doi.org/10.1088/2053-1583/acdd81} {\bibfield
  {journal} {\bibinfo  {journal} {2D Materials}\ }\textbf {\bibinfo {volume}
  {10}},\ \bibinfo {pages} {035034} (\bibinfo {year} {2023})}\BibitemShut
  {NoStop}%
\bibitem [{\citenamefont {Iakovlev}\ and\ \citenamefont
  {Glazov}(2024)}]{iakovlevLongitudinaltransverseSplittingFine2024}%
  \BibitemOpen
  \bibfield  {author} {\bibinfo {author} {\bibfnamefont {Z.~A.}\ \bibnamefont
  {Iakovlev}}\ and\ \bibinfo {author} {\bibfnamefont {M.~M.}\ \bibnamefont
  {Glazov}},\ }\href {https://doi.org/10.1016/j.jlumin.2024.120700} {\bibfield
  {journal} {\bibinfo  {journal} {J. Lumin.}\ }\textbf {\bibinfo {volume}
  {273}},\ \bibinfo {pages} {120700} (\bibinfo {year} {2024})}\BibitemShut
  {NoStop}%
\bibitem [{\citenamefont {Yagodkin}\ \emph {et~al.}(2025)\citenamefont
  {Yagodkin}, \citenamefont {Burfeindt}, \citenamefont {Iakovlev},
  \citenamefont {Kumar}, \citenamefont {Dewambrechies}, \citenamefont {Yücel},
  \citenamefont {Höfer}, \citenamefont {Gahl}, \citenamefont {Glazov},\ and\
  \citenamefont {Bolotin}}]{yagodkinFermiPolaronsStraininduced2025}%
  \BibitemOpen
  \bibfield  {author} {\bibinfo {author} {\bibfnamefont {D.}~\bibnamefont
  {Yagodkin}}, \bibinfo {author} {\bibfnamefont {K.}~\bibnamefont {Burfeindt}},
  \bibinfo {author} {\bibfnamefont {Z.~A.}\ \bibnamefont {Iakovlev}}, \bibinfo
  {author} {\bibfnamefont {A.~M.}\ \bibnamefont {Kumar}}, \bibinfo {author}
  {\bibfnamefont {A.}~\bibnamefont {Dewambrechies}}, \bibinfo {author}
  {\bibfnamefont {O.}~\bibnamefont {Yücel}}, \bibinfo {author} {\bibfnamefont
  {B.}~\bibnamefont {Höfer}}, \bibinfo {author} {\bibfnamefont
  {C.}~\bibnamefont {Gahl}}, \bibinfo {author} {\bibfnamefont {M.~M.}\
  \bibnamefont {Glazov}},\ and\ \bibinfo {author} {\bibfnamefont {K.~I.}\
  \bibnamefont {Bolotin}},\ }\href {https://doi.org/10.1038/s41467-025-66192-y}
  {\bibfield  {journal} {\bibinfo  {journal} {Nature Communications}\ }\textbf
  {\bibinfo {volume} {16}},\ \bibinfo {pages} {10232} (\bibinfo {year}
  {2025})}\BibitemShut {NoStop}%
\bibitem [{\citenamefont {Esser}\ \emph {et~al.}(2000)\citenamefont {Esser},
  \citenamefont {Runge}, \citenamefont {Zimmermann},\ and\ \citenamefont
  {Langbein}}]{esserPhotoluminescenceRadiativeLifetime2000}%
  \BibitemOpen
  \bibfield  {author} {\bibinfo {author} {\bibfnamefont {A.}~\bibnamefont
  {Esser}}, \bibinfo {author} {\bibfnamefont {E.}~\bibnamefont {Runge}},
  \bibinfo {author} {\bibfnamefont {R.}~\bibnamefont {Zimmermann}},\ and\
  \bibinfo {author} {\bibfnamefont {W.}~\bibnamefont {Langbein}},\ }\href
  {https://doi.org/10.1103/PhysRevB.62.8232} {\bibfield  {journal} {\bibinfo
  {journal} {Phys. Rev. B}\ }\textbf {\bibinfo {volume} {62}},\ \bibinfo
  {pages} {8232} (\bibinfo {year} {2000})}\BibitemShut {NoStop}%
\bibitem [{\citenamefont {Zipfel}\ \emph {et~al.}(2022)\citenamefont {Zipfel},
  \citenamefont {Wagner}, \citenamefont {Semina}, \citenamefont {Ziegler},
  \citenamefont {Taniguchi}, \citenamefont {Watanabe}, \citenamefont {Glazov},\
  and\ \citenamefont {Chernikov}}]{zipfelElectronRecoilEffect2022}%
  \BibitemOpen
  \bibfield  {author} {\bibinfo {author} {\bibfnamefont {J.}~\bibnamefont
  {Zipfel}}, \bibinfo {author} {\bibfnamefont {K.}~\bibnamefont {Wagner}},
  \bibinfo {author} {\bibfnamefont {M.~A.}\ \bibnamefont {Semina}}, \bibinfo
  {author} {\bibfnamefont {J.~D.}\ \bibnamefont {Ziegler}}, \bibinfo {author}
  {\bibfnamefont {T.}~\bibnamefont {Taniguchi}}, \bibinfo {author}
  {\bibfnamefont {K.}~\bibnamefont {Watanabe}}, \bibinfo {author}
  {\bibfnamefont {M.~M.}\ \bibnamefont {Glazov}},\ and\ \bibinfo {author}
  {\bibfnamefont {A.}~\bibnamefont {Chernikov}},\ }\href
  {https://doi.org/10.1103/PhysRevB.105.075311} {\bibfield  {journal} {\bibinfo
   {journal} {Phys. Rev. B}\ }\textbf {\bibinfo {volume} {105}},\ \bibinfo
  {pages} {075311} (\bibinfo {year} {2022})}\BibitemShut {NoStop}%
\bibitem [{\citenamefont {Fey}\ \emph {et~al.}(2020)\citenamefont {Fey},
  \citenamefont {Schmelcher}, \citenamefont {Imamoglu},\ and\ \citenamefont
  {Schmidt}}]{feyTheoryExcitonelectronScattering2020}%
  \BibitemOpen
  \bibfield  {author} {\bibinfo {author} {\bibfnamefont {C.}~\bibnamefont
  {Fey}}, \bibinfo {author} {\bibfnamefont {P.}~\bibnamefont {Schmelcher}},
  \bibinfo {author} {\bibfnamefont {A.}~\bibnamefont {Imamoglu}},\ and\
  \bibinfo {author} {\bibfnamefont {R.}~\bibnamefont {Schmidt}},\ }\href
  {https://doi.org/10.1103/PhysRevB.101.195417} {\bibfield  {journal} {\bibinfo
   {journal} {Phys. Rev. B}\ }\textbf {\bibinfo {volume} {101}},\ \bibinfo
  {pages} {195417} (\bibinfo {year} {2020})}\BibitemShut {NoStop}%
\bibitem [{\citenamefont {Combescot}\ and\ \citenamefont
  {Giraud}(2008)}]{combescotNormalStateHighly2008}%
  \BibitemOpen
  \bibfield  {author} {\bibinfo {author} {\bibfnamefont {R.}~\bibnamefont
  {Combescot}}\ and\ \bibinfo {author} {\bibfnamefont {S.}~\bibnamefont
  {Giraud}},\ }\href {https://doi.org/10.1103/PhysRevLett.101.050404}
  {\bibfield  {journal} {\bibinfo  {journal} {Phys. Rev. Lett.}\ }\textbf
  {\bibinfo {volume} {101}},\ \bibinfo {pages} {050404} (\bibinfo {year}
  {2008})}\BibitemShut {NoStop}%
\bibitem [{\citenamefont {Lan}\ and\ \citenamefont
  {Lobo}(2014)}]{lanSingleImpurityIdeal2014}%
  \BibitemOpen
  \bibfield  {author} {\bibinfo {author} {\bibfnamefont {Z.}~\bibnamefont
  {Lan}}\ and\ \bibinfo {author} {\bibfnamefont {C.}~\bibnamefont {Lobo}},\
  }\href@noop {} {\bibfield  {journal} {\bibinfo  {journal} {Journal of the
  Indian Institute of Science}\ }\textbf {\bibinfo {volume} {94}},\ \bibinfo
  {pages} {179} (\bibinfo {year} {2014})}\BibitemShut {NoStop}%
\bibitem [{\citenamefont {Parish}\ and\ \citenamefont
  {Levinsen}(2013)}]{parishHighlyPolarizedFermi2013}%
  \BibitemOpen
  \bibfield  {author} {\bibinfo {author} {\bibfnamefont {M.~M.}\ \bibnamefont
  {Parish}}\ and\ \bibinfo {author} {\bibfnamefont {J.}~\bibnamefont
  {Levinsen}},\ }\href {https://doi.org/10.1103/PhysRevA.87.033616} {\bibfield
  {journal} {\bibinfo  {journal} {Physical Review A}\ }\textbf {\bibinfo
  {volume} {87}},\ \bibinfo {pages} {033616} (\bibinfo {year}
  {2013})}\BibitemShut {NoStop}%
\bibitem [{\citenamefont {Wagner}\ \emph {et~al.}(2023)\citenamefont {Wagner},
  \citenamefont {Iakovlev}, \citenamefont {Ziegler}, \citenamefont {Cuccu},
  \citenamefont {Taniguchi}, \citenamefont {Watanabe}, \citenamefont {Glazov},\
  and\ \citenamefont {Chernikov}}]{wagnerDiffusionExcitonsTwoDimensional2023}%
  \BibitemOpen
  \bibfield  {author} {\bibinfo {author} {\bibfnamefont {K.}~\bibnamefont
  {Wagner}}, \bibinfo {author} {\bibfnamefont {Z.~A.}\ \bibnamefont
  {Iakovlev}}, \bibinfo {author} {\bibfnamefont {J.~D.}\ \bibnamefont
  {Ziegler}}, \bibinfo {author} {\bibfnamefont {M.}~\bibnamefont {Cuccu}},
  \bibinfo {author} {\bibfnamefont {T.}~\bibnamefont {Taniguchi}}, \bibinfo
  {author} {\bibfnamefont {K.}~\bibnamefont {Watanabe}}, \bibinfo {author}
  {\bibfnamefont {M.~M.}\ \bibnamefont {Glazov}},\ and\ \bibinfo {author}
  {\bibfnamefont {A.}~\bibnamefont {Chernikov}},\ }\href
  {https://doi.org/10.1021/acs.nanolett.2c03796} {\bibfield  {journal}
  {\bibinfo  {journal} {Nano Letters}\ }\textbf {\bibinfo {volume} {23}},\
  \bibinfo {pages} {4708} (\bibinfo {year} {2023})}\BibitemShut {NoStop}%
\bibitem [{\citenamefont {Landau}\ and\ \citenamefont
  {Lifshitz}(1977)}]{landauQuantumMechanicsNonRelativistic1977}%
  \BibitemOpen
  \bibfield  {author} {\bibinfo {author} {\bibfnamefont {L.~D.}\ \bibnamefont
  {Landau}}\ and\ \bibinfo {author} {\bibfnamefont {E.~M.}\ \bibnamefont
  {Lifshitz}},\ }\href@noop {} {\emph {\bibinfo {title} {Quantum {{Mechanics}}:
  {{Non-Relativistic Theory}}}}}\ (\bibinfo  {publisher}
  {Butterworth-Heinemann, Oxford},\ \bibinfo {year} {1977})\BibitemShut
  {NoStop}%
\bibitem [{\citenamefont {Voronov}\ and\ \citenamefont
  {Ivchenko}(2003)}]{voronovResonanceLightReflection2003}%
  \BibitemOpen
  \bibfield  {author} {\bibinfo {author} {\bibfnamefont {M.~V.}\ \bibnamefont
  {Voronov}}\ and\ \bibinfo {author} {\bibfnamefont {E.~L.}\ \bibnamefont
  {Ivchenko}},\ }\href@noop {} {\bibfield  {journal} {\bibinfo  {journal}
  {Phys. Solid. State}\ }\textbf {\bibinfo {volume} {45}},\ \bibinfo {pages}
  {168} (\bibinfo {year} {2003})}\BibitemShut {NoStop}%
\bibitem [{\citenamefont {Imamoglu}\ \emph {et~al.}(2021)\citenamefont
  {Imamoglu}, \citenamefont {Cotlet},\ and\ \citenamefont
  {Schmidt}}]{imamogluExcitonPolaronsTwodimensional2021}%
  \BibitemOpen
  \bibfield  {author} {\bibinfo {author} {\bibfnamefont {A.}~\bibnamefont
  {Imamoglu}}, \bibinfo {author} {\bibfnamefont {O.}~\bibnamefont {Cotlet}},\
  and\ \bibinfo {author} {\bibfnamefont {R.}~\bibnamefont {Schmidt}},\ }\href
  {https://doi.org/10.5802/crphys.47} {\bibfield  {journal} {\bibinfo
  {journal} {Comptes Rendus. Physique}\ }\textbf {\bibinfo {volume} {22}},\
  \bibinfo {pages} {89} (\bibinfo {year} {2021})}\BibitemShut {NoStop}%
\bibitem [{\citenamefont {Van~Tuan}\ and\ \citenamefont
  {Dery}(2023)}]{vantuanExcitonsPeriodicPotentials2023}%
  \BibitemOpen
  \bibfield  {author} {\bibinfo {author} {\bibfnamefont {D.}~\bibnamefont
  {Van~Tuan}}\ and\ \bibinfo {author} {\bibfnamefont {H.}~\bibnamefont
  {Dery}},\ }\href {https://doi.org/10.1103/PhysRevB.108.L081301} {\bibfield
  {journal} {\bibinfo  {journal} {Physical Review B}\ }\textbf {\bibinfo
  {volume} {108}},\ \bibinfo {pages} {L081301} (\bibinfo {year}
  {2023})}\BibitemShut {NoStop}%
\bibitem [{\citenamefont {Ivchenko}(2005)}]{ivchenko225}%
  \BibitemOpen
  \bibfield  {author} {\bibinfo {author} {\bibfnamefont {E.}~\bibnamefont
  {Ivchenko}},\ }\href@noop {} {\emph {\bibinfo {title} {Optical Spectroscopy
  of Semiconductor Nanostructures}}}\ (\bibinfo  {publisher} {Alpha Science
  International Ltd.},\ \bibinfo {address} {Harrow, UK},\ \bibinfo {year}
  {2005})\ p.\ \bibinfo {pages} {427}\BibitemShut {NoStop}%
\bibitem [{\citenamefont {Glazov}\ \emph {et~al.}(2014)\citenamefont {Glazov},
  \citenamefont {Amand}, \citenamefont {Marie}, \citenamefont {Lagarde},
  \citenamefont {Bouet},\ and\ \citenamefont
  {Urbaszek}}]{glazovExcitonFineStructure2014}%
  \BibitemOpen
  \bibfield  {author} {\bibinfo {author} {\bibfnamefont {M.~M.}\ \bibnamefont
  {Glazov}}, \bibinfo {author} {\bibfnamefont {T.}~\bibnamefont {Amand}},
  \bibinfo {author} {\bibfnamefont {X.}~\bibnamefont {Marie}}, \bibinfo
  {author} {\bibfnamefont {D.}~\bibnamefont {Lagarde}}, \bibinfo {author}
  {\bibfnamefont {L.}~\bibnamefont {Bouet}},\ and\ \bibinfo {author}
  {\bibfnamefont {B.}~\bibnamefont {Urbaszek}},\ }\href
  {https://doi.org/10.1103/physrevb.89.201302} {\bibfield  {journal} {\bibinfo
  {journal} {Phys. Rev. B}\ }\textbf {\bibinfo {volume} {89}},\ \bibinfo
  {pages} {201302} (\bibinfo {year} {2014})}\BibitemShut {NoStop}%
\end{thebibliography}

\end{document}